\documentclass[11pt,letterpaper]{article}

\usepackage[T1]{fontenc}
\usepackage{lmodern}
\usepackage[margin=1in,headheight=14pt,footskip=30pt]{geometry}
\usepackage{amsmath,amssymb,amsthm}
\usepackage{microtype}
\usepackage{booktabs}
\usepackage[shortlabels]{enumitem}
\usepackage{needspace}
\usepackage{xcolor}
\usepackage{tikz}
\ifdefined\pdfglyphtounicode
  \IfFileExists{glyphtounicode-cmex.tex}{\input{glyphtounicode-cmex.tex}}{}
\fi
\usepackage{hyperref}
\usepackage{bookmark}

\hypersetup{
  colorlinks=true,
  linkcolor=black,
  citecolor=black,
  urlcolor=black,
  pdfauthor={Alex Wice},
  pdftitle={Maximum Flow and Minimum-Cost Flow in Near-Linear Time},
  bookmarksnumbered=true
}

\newtheorem{theorem}{Theorem}[section]
\newtheorem{lemma}[theorem]{Lemma}
\newtheorem{corollary}[theorem]{Corollary}

\setlist{nosep,leftmargin=1.7em,topsep=4pt,itemsep=2pt}
\allowdisplaybreaks[1]

\newcommand{\keyequation}[3]{%
  \begin{tikzpicture}[baseline=(formula.base)]
    \node[inner xsep=7pt,inner ysep=8.5pt,minimum width=.87\linewidth,
          outer sep=0pt] (formula) at (0,0) {\(\displaystyle #2\)};
    \node[inner xsep=6pt,inner ysep=0pt,outer sep=0pt,
          font=\normalfont\small\bfseries] (caption) at (formula.north) {#1};
    \node[overlay,inner sep=0pt,outer sep=0pt,anchor=base west]
         at ([xshift=-30pt,yshift=15pt]formula.north west) {\hypertarget{panel.#3}{}};
    \draw[line width=.5pt,black!66]
       (caption.west) -- (formula.north west) -- (formula.south west)
       -- (formula.south east) -- (formula.north east) -- (caption.east);
  \end{tikzpicture}%
}

\newenvironment{proofoutline}{%
  \par\addvspace{5pt}\noindent\textbf{Outline}\par\nobreak
  \small
  \begin{itemize}[leftmargin=1.48em,labelsep=.55em,topsep=3pt,itemsep=2pt,parsep=0pt]
}{%
  \end{itemize}%
  \addvspace{13pt plus 1pt minus 1pt}%
}
\newcommand{\outlinegoal}{\item \textbf{Goal.}\enspace}
\newcommand{\Phase}{\mathsf{PotentialRefinement}}
\newcounter{pcalg}
\newcounter{pcline}

\newcommand{\pc}[2]{\par\noindent
  \refstepcounter{pcline}\makebox[1.6em][r]{\sffamily\scriptsize\color{black!65}\thepcline}\hspace{1em}\hspace*{#1em}#2\par}
\newcommand{\noteat}[2]{\hfill
  \mbox{\footnotesize\color{black!70}\(\triangleright\)~#1\enspace\S\ref{#2}}}

\newcommand{\algref}[1]{\hyperref[alg:#1]{Algorithm~\ref*{alg:#1}}}
\newenvironment{listing}[3]{
  \par\medskip\noindent\begin{minipage}{\linewidth}
  \setlength{\parindent}{0pt}\setlength{\parskip}{0pt}
  \refstepcounter{pcalg}\label{alg:#1}\setcounter{pcline}{0}
  \pdfbookmark[2]{Algorithm \thepcalg. #2}{listing.#1}
  \hrule\vspace{4pt}\textbf{Algorithm \thepcalg}\quad #3\par\vspace{3pt}\hrule\vspace{4pt}
  \small\setlength{\baselineskip}{14.3pt}
}{
  \par\vspace{4pt}\hrule\end{minipage}\par\medskip
}

\title{Maximum Flow and Minimum-Cost Flow\\in Near-Linear Time}
\author{Alex Wice\thanks{\href{mailto:alexwice@gmail.com}{\texttt{alexwice@gmail.com}}}}
\date{December 13, 2026\enspace$\cdot$\enspace Revised December 25, 2026}

\makeatletter
\renewcommand{\@maketitle}{
  \begingroup
  \centering
  {\LARGE \@title\par}
  \vspace{.65em}
  {\large \@author\par}
  \vspace{.35em}
  {\small \@date\par}
  \endgroup
}
\makeatother

\begin{document}

\maketitle

\vspace{-.12em}
\begingroup
\setlength{\topsep}{4pt}
\begin{abstract}
\setlength{\baselineskip}{12.5pt}
\setlength{\leftskip}{.2em}\setlength{\rightskip}{.2em}
We give randomized algorithms for exact maximum flow and minimum-cost flow in directed graphs
with \(n\) vertices and \(m\) arcs. Both run in \mbox{\(O((m+n)\log^{O(1)}(n+W))\)} expected time
for integral capacities, costs and demands of magnitude at most \(W\). We use the cuts of a static
congestion approximator as coordinates for convex optimization over vertex potentials. To bound
the accumulated variance of our gradient estimates, we apply linear coupling to the sum of the
objective and the error in its tangent approximation.
\end{abstract}
\endgroup

\begingroup
\setlength{\baselineskip}{13.05pt}
\makeatletter
\renewcommand\section{\@startsection{section}{1}{\z@}{-1.8ex plus -.5ex minus -.3ex}{1.4ex plus .2ex}{\normalfont\Large\bfseries}}
\makeatother
\setlength{\parskip}{2.25pt plus .3pt minus .35pt}
\section{Introduction}

We solve maximum flow and minimum-cost flow in \((m+n)\log^{O(1)}n\) expected time
for integral data bounded by \(n^{O(1)}\). Our Las Vegas algorithms certify optimality by a minimum cut
(Corollary~\ref{thm:main}) or integral vertex prices (Theorem~\ref{thm:mincost}) and certify infeasibility when necessary.

Chen et al.~\cite{CKLPPS} and van den Brand et al.~\cite{VDB} obtained
\(m^{1+o(1)}\) time using interior-point methods and dynamic searches for approximate
min-ratio cycles or cuts. For maximum flow, Li and Wice~\cite{LW} dispensed with the
outer interior-point method but retained the dynamic cut search. Neither of our algorithms
requires a dynamic search for a min-ratio cycle or cut.

We solve minimum-cost flow first. Two expensive arcs per vertex make the
half-capacity flow feasible. We split each arc into two edges, one for flow and one for slack.
Starting near the midpoint, we repeatedly double the weight on cost and the vertex
potentials, halving every trial flow and slack. If we start on the path, the new error and the
movement of the target sum to exactly half the number of split edges~\eqref{eq:cost-cross}.

Our subroutine \(\Phase\) quarters a bound on the symmetric error
\(\sum_e(x_e-y_e)^2/(x_e y_e)\) between trial and target flows \(x,y\).
The initial error bounds the total variation of the change in potentials,
weighted by the initial flows. By duality, a static congestion approximator gives a
representation of this change with small \(\ell_1\)-norm in its cut coordinates.
The same cuts suffice throughout the call because only the initial and target potentials
enter this comparison.

\looseness=-1
A cut may cross every edge, so computing a single partial derivative of
our objective \(f\) can cost as much as computing the whole gradient.
We store tangents to the edge terms of \(f\), giving an affine approximation
\(\mathcal A\). Sampling at most one edge crossing cut \(i\) gives an unbiased
estimate \(C\) of the correction \(\partial_i f-\partial_i\mathcal A\).
Since slope errors can cancel, \(C\) can have large variance even when the
true correction is zero. By convexity the gaps between edge terms and their tangents are nonnegative, so they cannot cancel. The smaller their sum \(f-\mathcal A\),
the tighter our bound on the variance of~\(C\).

We exploit this bound by applying linear coupling~\cite{AO} to minimize the
augmented objective \(f+(f-\mathcal A)\), seeking points where both \(f\)
and the approximation error are small. Since \(C\) already estimates
\(\partial_i(f-\mathcal A)\), we can estimate \(\partial_i f\) by \(\partial_i\mathcal A+C\)
and \(\partial_i(2f-\mathcal A)\) by \(\partial_i\mathcal A+2C\) from just one sampled edge.
We show that the accumulated variance is small enough to refine the
potentials in near-linear time.

\smallskip
\small\noindent\textbf{Organization.}\enspace
Section~\ref{sec:mincost} reduces minimum-cost flow to potential refinement.
Sections~\ref{sec:phase} and~\ref{sec:updates} formulate and solve the convex problem.
Section~\ref{sec:recovery} recovers an optimum and derives maximum flow.
Appendix~\ref{sec:technical} covers parameters, local bounds and finite precision.
Appendix~\ref{sec:hierarchy-proof} constructs the cuts in rational arithmetic.

\par
\endgroup

\clearpage

\section{Minimum-cost flow by doubling the cost multiplier}\label{sec:mincost}

\begin{theorem}[Minimum-cost flow]\label{thm:mincost}
Let a directed multigraph on \(n\ge1\) vertices and \(m\) arcs have capacities \(u\),
costs \(c\) and prescribed net inflows \(b\), all integral, with \(0\le u_i\le U_0\), \(|c_i|\le C_0\) and
\(|b_v|\le D_0\). Write \(B_0\) for its incidence matrix, positive at arc heads. In
\[
  O\!\left((n+m)\log^{O(1)}(n+U_0+C_0+D_0)\right)
\]
expected sequential time we can find an integral minimizer of \(c^\top f\) subject to
\(B_0f=b,\ 0\le f\le u\), together with integral vertex prices certifying optimality,
or certify infeasibility.%
\footnote{We use a sequential word RAM with \(\Theta(\log(2+m+n+U_0+C_0+D_0))\)-bit words.
For larger operands we count each bit or word operation in standard algorithms
such as schoolbook multiplication. Each random bit costs one unit (Appendix~\ref{sec:parameters}).
In running-time bounds \(\log x=\log_2\max\{2,x\}\).}
\end{theorem}

\begin{listing}{cost}{Minimum-cost flow}{\(\mathsf{MinCostFlow}(B_0,u,c,b)\)}
\setlength{\baselineskip}{16.4pt}
\pc{0}{If \(\sum_v b_v\ne0\), return this sum as a certificate of infeasibility.}
\pc{0}{Discard zero-capacity arcs. Group by tail, head and cost.\noteat{Groups}{sec:parameters}}
\pc{0}{Add the root arcs. Ground all potentials at \(r\). Split each arc into two edges.\noteat{Midpoint}{sec:cost-augment}}
\pc{0}{Set \(d\gets Br^0\), choose \(D\) and initialize \(P\) near the midpoint.\noteat{Initialization}{sec:howmany}}
\pc{0}{\textbf{for} \(\tau=\tau_{\min},2\tau_{\min},\ldots,\tau_{\max}\) \textbf{do}\noteat{Scales}{sec:parameters}}
\pc{1.2}{Set \(\eta\gets\tau a^c\) and \(G\gets D\).\noteat{Offsets}{sec:cost-path}}
\pc{1.2}{\textbf{if} \(\tau>\tau_{\min}\) \textbf{then} \(P\gets 2P\), including the private vertices.\noteat{Doubling}{sec:cost-warm}}
\pc{1.2}{Set \(\epsilon\gets1/4\) except at the last scale, where \(\epsilon\gets\epsilon_*\).}
\pc{1.2}{\textbf{while} \(G>\epsilon\) \textbf{do} \(P\gets\Phase(P,d,G)\), \(G\gets G/4\).}
\pc{0}{Correct the net inflows. Round and verify the flow and prices.\noteat{Recovery}{sec:cost-recovery}}
\pc{0}{If a root arc carries flow, find a violating cut. Otherwise expand the flow.\noteat{Search}{sec:cost-remove}}
\pc{0}{Verify on the input. Return the answer on success and restart on failure.\hfill{\footnotesize\color{black!70}\(\triangleright\)~Limits \S\ref{sec:work}, \S\ref{sec:bits}}}
\end{listing}

\begin{proofoutline}
\outlinegoal Reduce minimum-cost flow to \(O(\log^2 N)\) calls to \(\Phase\),
where \(N\) is polynomial in the input dimensions and magnitudes.
\item Make the midpoint feasible, then increase the weight \(\tau\) on cost until we can recover an optimum.
\item Double the potentials with \(\tau\). Identity~\eqref{eq:cost-cross} bounds the starting error at each new scale.
\item Use Theorem~\ref{thm:phase} to reduce this error by a constant factor per call.
Section~\ref{sec:recovery} gives the final recovery and verification.
\end{proofoutline}

\noindent
The algorithm follows a path of strictly feasible flows \(z_\tau\) on an augmented
graph. For small \(\tau\), the logarithmic terms in
\[
       \tau c^\top z-\sum_i \bigl(\ln z_i+\ln(u_i-z_i)\bigr)
\]
favor the midpoint of every arc. For large \(\tau\), a minimizer must have nearly
optimal cost. The targets \(z_\tau\) all have the same net inflows. The key to taking
large steps along this path is to let our \emph{trial} flows violate those constraints.

\clearpage
\subsection{Making half capacity feasible}\label{sec:cost-augment}

After checking \(\sum_v b_v=0\), discard zero-capacity arcs and sum the capacities of
parallel arcs of equal cost. We keep loops since a negative-cost loop can lower the objective
even though its incidence column is zero. Call the \(m'\) remaining arcs \emph{original arcs}.

At half capacity, vertex \(v\) needs an additional net inflow of
\(\delta_v/2=b_v-(B_0u)_v/2\). Introduce a root \(r\) with \(b_r=0\).
For each original vertex \(v\) add two \emph{artificial arcs}, also called \emph{root arcs},
\[
   r\longrightarrow v \quad\text{of capacity }1+(\delta_v)_+,\qquad
   v\longrightarrow r \quad\text{of capacity }1+(-\delta_v)_+ ,
\]
where \(a_+=\max\{a,0\}\). Each root arc costs \(c_r=1+\sum_{i\ \mathrm{original}}u_i|c_i|\).
This exceeds the cost of any simple residual path on the original arcs (Section~\ref{sec:cost-remove}).

At half capacity the two arcs supply exactly \(\delta_v/2\). The extra unit on each arc
keeps the midpoint strictly interior. The root balances since \(\sum_v\delta_v=0\),
even if an input component has nonzero total demand. The arcs out of \(r\) form
a spanning tree for the final correction.

The \emph{augmented vertices} are the original vertices and \(r\). Henceforth \(B_0,b,u,c\) refer
to this augmented instance with \(m_0=m'+2n\) arcs.

\paragraph{One edge for flow, one for slack.}
Replace each arc \(i=(v,w)\) by two edges from a private vertex \(p_i\).
Edge \((i,+)\) goes to \(w\) and carries the flow at cost \(c_i\).
Edge \((i,-)\) goes to \(v\) and carries the slack at zero cost.
A loop gives two parallel edges.
\[
\begin{tikzpicture}[font=\small,>=stealth,
  vertex/.style={draw=black!65,circle,inner sep=0pt,minimum size=16pt},
  flow/.style={->,teal!70!black,line width=.85pt},
  slack/.style={->,blue!55!black,line width=.85pt}]
  \node[vertex] (tail) at (0,0) {\(v\)};
  \node[vertex] (head) at (2.6,0) {\(w\)};
  \draw[flow] (tail) -- node[above] {\(f_i\)} (head);
  \node at (3.85,0) {\(\Longrightarrow\)};
  \node[vertex] (v) at (5.1,0) {\(v\)};
  \node[vertex,fill=teal!8] (p) at (7.7,0) {\(p_i\)};
  \node[vertex] (w) at (10.3,0) {\(w\)};
  \draw[slack] (p) -- node[above] {\(u_i-f_i\)} (v);
  \draw[flow] (p) -- node[above] {\(f_i\)} (w);
\end{tikzpicture}
\]
The root arcs ensure connectivity after splitting. Write \(B\) for the incidence matrix,
positive at heads, and \(E\) for the \(2m_0\) edges. The midpoint, costs and net inflows are
\[
  (r^0_{i,+},r^0_{i,-})=(u_i/2,u_i/2),\qquad
  (a^c_{i,+},a^c_{i,-})=(c_i,0),\qquad d=Br^0 .
\]
For an arc flow \(f\), write \(\bar f=(f,u-f)\). Then \(B\bar f-d=(B_0f-b,0)\),
with the private vertices last. Conversely, the private equations of \(By=d\) force
\(y_{i,+}+y_{i,-}=u_i\), so every nonnegative solution is the split vector of a feasible flow.

\subsection{The target at a fixed cost scale}\label{sec:cost-path}

For \(\tau\ge0\) let \(y_\tau=\bar z_\tau\) minimize the barrier objective in split form,
\begin{equation}\label{eq:cost-center}
      \tau (a^c)^\top y-\sum_{e\in E}\ln y_e
           \qquad\text{subject to}\qquad By=d,\quad y>0 .
\end{equation}
The midpoint \(r^0\) is feasible, the feasible set is bounded and the objective
tends to infinity at its boundary. Thus the minimum exists and is unique by strict
convexity. At \(\tau=0\) the minimizer is \(r^0\).

The gradient \(\tau a^c-1/y_\tau\) is orthogonal to \(\ker B\), so it equals
\(B^\top Y_\tau\) for a potential \(Y_\tau\). We set \(Y_\tau(r)=0\) to fix the additive
constant. With offsets \(\eta=\tau a^c\), the trial flow at \(P\) and the equation
for the target potential \(Y=Y_\tau\) are
\begin{equation}\label{eq:phase-rule}
  \keyequation{Flow from vertex potentials}{%
    X_e(P)=\frac{1}{\eta_e-B_e^\top P},\qquad BX(Y)=d .%
  }{eq:phase-rule}
\end{equation}%
\bookmark[dest=panel.eq:phase-rule,level=3]{(\theequation)\space Flow from vertex potentials}
We require positive denominators. Writing the scale explicitly, we have
\begin{equation}\label{eq:cost-rule}
 X_{i,+}(P;\tau)=\frac{1}{\tau c_i-P(w)+P(p_i)},\qquad
 X_{i,-}(P;\tau)=\frac{1}{-P(v)+P(p_i)} .
\end{equation}

\clearpage
Pair \(1/y_\tau=\tau a^c-B^\top Y_\tau\) with \(\bar w-y_\tau\) for any feasible
augmented flow \(w\), allowing zero flow or slack. The potential term vanishes
since \(B\bar w=By_\tau\). We obtain
\begin{equation}\label{eq:cost-compare}
  \sum_{e\in E}\frac{\bar w_e}{y_{\tau,e}}=|E|+\tau c^\top(w-z_\tau).
\end{equation}
Taking \(w\) optimal and using nonnegativity of the ratios shows that
\(c^\top z_\tau-\mathrm{OPT}\le |E|/\tau\) for \(\tau>0\), where \(\mathrm{OPT}\)
is the minimum augmented cost.

\subsection{Why doubling works}\label{sec:cost-warm}

Doubling \(\tau\) alone can make a denominator negative. Doubling \(P\) as well
keeps every denominator positive and gives
\[
                X(2P;2\tau)=\tfrac12 X(P;\tau).
\]
Even with \(P=Y_\tau\), the new trial supplies only half the required amount
at every private vertex. To measure how far it is from the new target, put
\[
  \Delta(a,b)=\frac{(a-b)^2}{ab}=\frac ab+\frac ba-2,\qquad
  J(x,y)=\sum_{e\in E}\Delta(x_e,y_e).
\]
This \emph{symmetric error} counts flow and slack on equal terms.

For this calculation abbreviate \(y_\tau,y_{2\tau}\) to \(x,y\). The targets have the same net inflows,
and subtracting their reciprocal equations eliminates the costs. Thus
\[
   B(x-y)=0,\qquad 2/x-1/y=B^\top(Y_{2\tau}-2Y_\tau).
\]
Taking the inner product gives
\(0=(x-y)^\top(2/x-1/y)=3|E|-\sum_e(2y_e/x_e+x_e/y_e)\).
Rearranging, we get
\begin{equation}\label{eq:cost-cross}
  \keyequation{Warm start after doubling}{%
       \underbrace{J(y_\tau/2,y_{2\tau})}_{\text{starting error}}
           +\underbrace{J(y_\tau,y_{2\tau})}_{\text{movement of the target}}
       =\frac{|E|}{2}.%
  }{eq:cost-cross}
\end{equation}%
\bookmark[dest=panel.eq:cost-cross,level=3]{(\theequation)\space Warm start after doubling}
In particular, the starting error is at most \(|E|/2\). Halving a flow incurs
exactly this much error relative to the flow itself. Each unit of movement
of the target reduces the starting error by one.%
\footnote{The same calculation works for any multiplier \(\lambda>0\).
With \(x=y_\tau\) and \(y=y_{\lambda\tau}\), pairing \(x-y\) with \(\lambda/x-1/y\)
gives \(J(x/\lambda,y)+J(x,y)=(\lambda-1)^2|E|/\lambda\).}

We need only a rough approximation to \(x\) to take advantage of this identity.
If \(x'_e/x_e\in[1/2,2]\) for all \(e\), then bounding each ratio separately gives
\begin{equation}\label{eq:factor-two}
            J(x',y)\le 2J(x,y)+2|E|.
\end{equation}
This explains the stopping rule in \algref{cost}. If \(J(x',x)\le1/4\), no ratio can leave
\([1/2,2]\), since even at either endpoint its contribution would be \(1/2\).
Applying~\eqref{eq:factor-two} to the halved vectors gives
\(J(x'/2,y)\le2J(x/2,y)+2|E|\le3|E|\) by~\eqref{eq:cost-cross}.
We never need to know how far the target moved.

\clearpage
\begingroup
\setlength{\parskip}{3.2pt plus .4pt minus .2pt}
\subsection{Potential refinement}\label{sec:howmany}

At a fixed scale write \(J(P)=J(X(P),X(Y))\), or \(J_\tau(P)\) when the scale matters.
We know \(d\) but neither \(Y\) nor \(J(P)\). A \emph{phase} quarters an upper bound \(G\) on the error.
Throughout, \(\widetilde O\) suppresses powers of \(h\).

\begin{theorem}[Potential refinement]\label{thm:phase}
Fix a connected graph of size \(s=|V|+|E|\) with grounding vertex \(r\), oriented edges
and offsets \(\eta_e\) of either sign. Use~\eqref{eq:phase-rule} with positive denominators.
For an integer \(h\ge h_*\), set \(N=2^h\). Take powers of four \(D,G\) with
\(sh^3\le D\le N\) and \(N^{-110}\le G\le D\).
Suppose \(P_0(r)=Y(r)=0\), \(BX(Y)=d\), \(J(P_0)\le G\) and every entry
of \(X(P_0)\) and \(X(Y)\) lies in \([N^{-20},N^{20}]\).%
\footnote{Choose the absolute integer \(h_*\) large enough for Appendix~\ref{sec:phaseparameters}, in particular \(K^4\le N\).
A fixed polynomial
\(B_{\rm in}\) in \(h\) bounds the bits per entry of rational \(\eta\) and dyadic \(d,P_0\).
The output \(P\) lies on the \(N^{-2000}\) grid and uses \(O(B_{\rm in}+h)\) bits per entry
(Appendix~\ref{sec:bits}), hence \(O(h)\) in every phase of \algref{cost} (Appendix~\ref{sec:parameters}).}
Then \(\Phase(P_0,d,G)\) takes \(\widetilde O(D)\) sequential work and with probability
at least \(1-h^{-6}\) returns \(P\) with \(P(r)=0\), positive denominators and \(J(P)\le G/4\).
\end{theorem}

The starting net inflows \(BX(P_0)\) need not equal \(d\). Sections~\ref{sec:phase} and~\ref{sec:updates} prove the theorem.

\paragraph{Endpoints of the path.}
At \(\tau=0\) we know the solution. Put zero on the augmented vertices
and \(2/u_i\) at each private vertex \(p_i\). By~\eqref{eq:cost-rule}, this gives the
midpoint \(r^0\). The first step is to turn on the costs. We keep these potentials
up to rounding and take a small positive multiplier \(\tau_{\min}\).

We want to start close to the midpoint and finish close enough to an optimum to round
the prices to integers. We therefore choose
\[
   \tau_{\min}\sum_i u_i|c_i|\le 1,\qquad
   \frac{2m_0}{\tau_{\max}}<\frac{1}{n+1}.
\]
The first inequality limits the variation of the cost term over the whole box.
The second will bound the duality gap of the flow we recover in
Section~\ref{sec:cost-recovery}. At this last scale we refine to a smaller error
\(\epsilon_*\) so that correcting the net inflows uses only a small fraction of the
available margins. Appendix~\ref{sec:parameters} gives explicit choices.

\begin{lemma}\label{lem:cost-schedule}
\algref{cost} uses \(O(h^2)\) phases per run. If the preceding phases
succeed, the next call meets the hypotheses of Theorem~\ref{thm:phase}.
If all succeed, \(J_{\tau_{\max}}(P)\le\epsilon_*\).
\end{lemma}

\begin{proof}
At \(\tau=\tau_{\min}\) the two entries in each target pair sum to the capacity, so
\(\sum_e y_{\tau,e}/r^0_e=|E|\). Taking the midpoint in~\eqref{eq:cost-compare}
bounds the sum of the reverse ratios by \(|E|+1\). Hence \(J(r^0,y_\tau)\le1\).
The initial trial flows are within a factor of two of \(r^0\), so by~\eqref{eq:factor-two}
the initial error is at most \(2+2|E|\le D\).

At subsequent scales, \eqref{eq:cost-cross} and~\eqref{eq:factor-two} give starting
error at most \(3|E|\le D\). Each successful phase maintains \(J_\tau(P)\le G\)
when we quarter \(G\). Thus the known bound \(G\) suffices for the stopping test
at every scale. Grounding and positive denominators persist under doubling and
successful calls. Appendix~\ref{sec:parameters} checks the ranges of \(D,G\), the input grids and,
by~\eqref{eq:cost-margins}, both flow ranges whenever \(J_\tau(P)\le D\).
There are \(O(h)\) phases at each of \(O(h)\) scales.
\end{proof}

We can now set the costs aside. For the next two sections we fix one call to
\(\Phase\), with offsets \(\eta\), net inflows \(d\) and an error bound \(G\).
\par\endgroup

\clearpage

\section{From potential refinement to convex optimization}\label{sec:phase}

To prove Theorem~\ref{thm:phase} we must bound \(J\) without knowing the
target flow on each edge. We are given only its net inflows \(d=BX(Y)\).

\begin{proofoutline}
\outlinegoal Construct a convex objective in cut coordinates whose gap
and tangent error together bound \(J\).
\item The excess net inflows form the gradient of a convex function.
Its gap alone can be arbitrarily small compared with \(J\). The missing
term is the error at \(Y\) of the tangent plane at the trial point.
\item Lemma~\ref{lem:rows} represents \(Y-P_0\) in cut coordinates of
small \(\ell_1\)-norm. Each edge crosses only polylogarithmically many cuts.
\item An edge flow can grow without bound as its denominator approaches
zero. We penalize large increases in flow to bound the curvature of the
logarithmic terms.
\item The target itself may incur the penalty. Moving it slightly towards
\(P_0\) eliminates the penalty and gives the comparison point in
Theorem~\ref{thm:reduction}.
\end{proofoutline}

\noindent
Ground all potentials at \(r\) as in Theorem~\ref{thm:phase}. Subtracting reciprocals
in~\eqref{eq:phase-rule} gives
\(B_e^\top(P-Y)=1/X_e(Y)-1/X_e(P)\). Multiplying by \(X_e(P)-X_e(Y)\) and
summing over edges, we obtain
\[
  J(P)=\sum_e\Delta(X_e(P),X_e(Y))=(P-Y)^\top(BX(P)-d).
\]
The second factor, the vector of excess net inflows, is the gradient of a convex function. Set
\[
   V(P)=-\sum_e\ln(\eta_e-B_e^\top P)-d^\top P+c_V,
   \qquad \nabla V(P)=BX(P)-d ,
\]
where \(c_V\) makes \(V(P_0)=0\). Since \(\nabla V(Y)=0\), the minimum of \(V\) is \(V_*=V(Y)\).

For a differentiable convex function \(f\), the \emph{tangent error}
\[
  D_f(U,v)=f(U)-f(v)-\nabla f(v)^\top(U-v)
\]
is the amount by which the tangent plane at \(v\) underestimates \(f(U)\).
This is the Bregman divergence. Expanding it for \(V\) yields
\begin{equation}\label{eq:gap-tangent}
  \keyequation{Decomposition of the symmetric error}{%
    J(P)=(P-Y)^\top\nabla V(P)
      =\underbrace{D_V(P,Y)}_{\text{objective gap}}
       +\underbrace{D_V(Y,P)}_{\text{tangent error}} .%
  }{eq:gap-tangent}
\end{equation}%
\bookmark[dest=panel.eq:gap-tangent,level=2]{(\theequation)\space Decomposition of the symmetric error}

Here \(D_V(P,Y)=V(P)-V_*\) since the tangent plane at \(Y\) is horizontal.

\begin{theorem}[Flow error in cut coordinates]\label{thm:reduction}
Assume the input hypotheses of Theorem~\ref{thm:phase} and fix
\(\sigma=\Theta(h^{-12})\).%
\footnote{Throughout the proof we take \(\sigma=2^{-22}h^{-12}\).}
In \(\widetilde O(D)\) work we can construct an affine map \(v\mapsto P(v)\)
on the cut coordinates with \(P(0)=P_0\) and a differentiable convex objective
\(f(v)\ge V(P(v))\) with \(f(0)-V_*\le G\). With probability at least \(1-N^{-10}\),
there is a comparison point \(U\) satisfying
\[
 P(U)=(1-\sigma)Y+\sigma P_0,\qquad \|U\|_1\le R\sqrt{DG}
\]
for a known \(R=h^{O(1)}\). We have \(f(U)-V_*\le\sigma G\) and, for every
\(v\) in the domain of \(f\),
\[
  J(P(v))\le 3\bigl(f(v)-V_*+D_f(U,v)\bigr).
\]
\end{theorem}

The algorithm needs neither \(U\) nor \(V_*\).
\clearpage

\subsection{The objective gap and the tangent error}\label{sec:objective}

The two terms in~\eqref{eq:gap-tangent} differ only in the order of their
arguments. On a single edge, exchanging these arguments can change the
divergence by an arbitrarily large factor.

Let \(a_e=X_e(P_0)\). By~\eqref{eq:phase-rule},
\(1/X_e(P)=1/a_e-B_e^\top(P-P_0)\). An increase of \(1/a_e\)
in \(B_e^\top P_0\) would make the denominator vanish. Measuring
changes in units of this distance to the \emph{pole}, we obtain the
\emph{normalized drops}
\[
  p_e=a_e B_e^\top(P-P_0),\qquad q_e=a_e B_e^\top(Y-P_0).
\]
The flow is \(X_e(P)=a_e/(1-p_e)\), so the pole is at \(p_e=1\).
Write \(j(p)=p/(1-p)\) for the relative change in flow,
\(j(p_e)=(X_e(P)-a_e)/a_e\). Substituting \(d=BX(Y)\) into
\(V\) and using \(X_e(Y)=a_e/(1-q_e)\) gives
\[
 V(P)-V_*=\sum_e V_e(p_e),\qquad
 V_e(p)=\int_{q_e}^p\bigl(j(w)-j(q_e)\bigr)\,dw .
\]
Set \(s_e=X_e(Y)/X_e(P)=(1-p_e)/(1-q_e)\) and \(\phi(s)=s-1-\ln s\).
Integration gives \(V_e(p_e)=\phi(s_e)\). Interchanging \(P\) and
\(Y\) gives \(D_V(Y,P)=\sum_e\phi(1/s_e)\). Thus the symmetric
error on edge \(e\) is
\begin{equation}\label{eq:link-error}
 J_e(P)=\phi(s_e)+\phi(1/s_e)
   =(p_e-q_e)(j(p_e)-j(q_e))
   =\frac{(p_e-q_e)^2}{(1-p_e)(1-q_e)} .
\end{equation}

For example, take a star with \(G\) leaves, unit offsets and \(P_0=0\).
Direct the edges away from the grounded center. Set \(Y=1-G\) at one leaf
and zero elsewhere, and \(d=BX(Y)\).%
\footnote{To meet Theorem~\ref{thm:phase}, take \(G=2^{h/2}\) for large \(h\) divisible by four.
Then \(d\) is dyadic and the least power of four \(D\ge(2G+1)h^3\) is \(o(N)\).}
Only one flow changes, from \(1\) to \(1/G\). Thus
\[
 V(P_0)-V_*=\ln G-1+1/G,\qquad D_V(Y,P_0)=G-1-\ln G .
\]
The gap is \(o(\sigma G)\), yet \(J(P_0)=G-2+1/G\) nearly attains the bound \(G\).

\subsection{Cut coordinates}\label{sec:coordinates}

To obtain the bound on \(\|U\|_1\) in Theorem~\ref{thm:reduction}, it suffices
to represent \(Y-P_0\) in cut coordinates with \(\ell_1\)-norm
\(\widetilde O(\sqrt{DG})\). The initial error already gives such a
bound on the normalized drops \(q_e\). Indeed, \(J_e(P_0)=q_e^2/(1-q_e)\)
by~\eqref{eq:link-error}, so Cauchy--Schwarz gives
\[
 \biggl(\sum_e|q_e|\biggr)^2\le
 \biggl(\sum_e J_e(P_0)\biggr)\biggl(\sum_e(1-q_e)\biggr)
 \le G\biggl(D+\sum_e|q_e|\biggr).
\]
Write \(t=\sqrt{G/D}\). Solving the quadratic inequality gives
\(\sum_e|q_e|\le G+\sqrt{DG}\le 2Dt\), since \(G\le D\).
We can interpret \(\sum_e|q_e|\) as the total variation of \(Y-P_0\)
by weighting each edge by its initial flow. Indeed,
\[
 \sum_e|q_e|=\sum_{e=uv}a_e\bigl|(Y-P_0)_u-(Y-P_0)_v\bigr| .
\]

More generally, let \(w_e>0\) and write \(w(\partial S)\) for the total
weight of the edges crossing \(S\). The total variation of \(\mathbf1_S\)
is \(w(\partial S)\), so we normalize each nontrivial cut by taking
\(\mathbf1_S/w(\partial S)\) as its coordinate direction. A coefficient
\(y\) then adds \(y/w(\partial S)\) to the potential of each vertex in \(S\).

Consider a path on four vertices with successive edge weights \(w,1,w\).
Raising the first two potentials by one uses coefficients \(w\) and
\(w+1\) on the singleton cuts. For the cut consisting of the pair, a
coefficient of one suffices, since only the middle edge crosses it.

With all cuts available we can represent any potential \(P\) at a cost equal to
its total variation. List its values \(\alpha_1<\cdots<\alpha_k\). Starting from
\(\alpha_1\), raise \(\{v:P_v\ge\alpha_j\}\) by \(\alpha_j-\alpha_{j-1}\) for
\(j=2,\ldots,k\). Each edge \(e=uv\) contributes exactly \(w_e|P_u-P_v|\)
to the coefficient norm.

The level sets of \(Y-P_0\) are unknown. Instead, choose a fixed family of cuts
\(S_i\) including the singletons. Put \(W_i=w(\partial S_i)\) and
\(b(S)=\sum_{v\in S}b_v\). By linear programming duality,
\[
 \min_{c,y}\biggl\{\|y\|_1:P=c\mathbf1+\sum_i\frac{y_i}{W_i}\mathbf1_{S_i}\biggr\}
 =
 \max_b\bigl\{b^\top P: b\perp\mathbf1,\ |b(S_i)|\le W_i\ \forall i\bigr\}.
\]
For a congestion approximator~\cite{RST,Peng} of quality \(\Gamma\), each feasible \(b\) satisfies
\(|b(S)|\le\Gamma w(\partial S)\) on \emph{every} cut. Applying this inequality to
the level sets above gives \(b^\top P\le\Gamma\sum_{e=uv}w_e|P_u-P_v|\).
This is the \emph{dual guarantee}~\eqref{eq:static-coordinates}.
For approximate undirected maximum flow~\cite{KLOS,Sherman}, Sherman~\cite[proof of Lemma~2.4]{Sherman}
obtains potentials from the transpose of a congestion approximator. Sidford and Tian~\cite{STian}
use edge flows as coordinates and an approximator to measure the residual demand.
Here the cuts themselves are coordinates for the potentials.

\begin{lemma}[Representing potentials by cuts]\label{lem:rows}
Let \((\mathcal V,E,w)\) be a connected undirected graph of size
\(s=|\mathcal V|+|E|\le N\) with weights \(w_e\in[N^{-21},N^{21}]\)
on a common dyadic grid of \(O(h)\) bits.%
\footnote{The construction uses \(s\,h^{O(1)}\) bit operations
and outputs the exact \(W_i\). We take \(a_e^-=2^{\lfloor\log_2 a_e\rfloor}\)
so that cut weights can be summed exactly on this grid, even for rational \(a_e\).
Theorem~\ref{thm:phase} gives the required range.}
In \(\widetilde O(s)\) work we can construct cuts \(S_i\) of weights
\(W_i=w(\partial S_i)>0\). For each vertex we list the sets containing it.
For each edge we list the cuts it crosses and the endpoint in each set.
Every list has length \(O(h^2)\).

With probability at least \(1-N^{-10}\), the following holds simultaneously for all
potentials \(P\). There is a choice of coefficients \(c\) and \(y_i\) such that
\begin{equation}\label{eq:static-coordinates}
  \keyequation{Dual guarantee of the congestion approximator}{%
    P=c\mathbf 1+\sum_i\frac{y_i}{W_i}\mathbf 1_{S_i},
  \qquad
  \sum_i |y_i|\le\Gamma\sum_{e=uv\in E}w_e|P_u-P_v|,%
  }{eq:static-coordinates}
\end{equation}%
\bookmark[dest=panel.eq:static-coordinates,level=3]{(\theequation)\space Dual guarantee of the congestion approximator}
where \(\Gamma=h^{O(1)}\) is a known upper bound.
\end{lemma}

\begin{proof}
It remains to construct a family of the required quality. For one vertex the constant
alone suffices. For cut construction alone, discard loops and combine parallel edges by
summing their weights. This preserves every cut capacity. Scale the weights to integers.%
\footnote{The grid permits a common multiplier \(\Lambda=2^{O(h)}\). The scaled total
is at most \(\Lambda sN^{21}=2^{O(h)}\). Scaling demands and capacities together
leaves all cut ratios unchanged. For polynomial capacity ratios see
also~\cite[Theorem~3.2]{LNPS}.}
We use the bottom-up construction of~\cite{LRW,FLL} with the modifications in
Appendix~\ref{sec:hierarchy-proof}. Theorem~\ref{thm:hierarchy} gives quality
\(\Gamma=h^{O(1)}\) with \(O(h)\) sets per vertex.

Keep the nontrivial sets from \(5h\) independent runs. The probability that all fail
is at most \(4^{-5h}=N^{-10}\). One successful family suffices, since additional tests
only restrict the dual feasible set. The duality argument above now gives
\eqref{eq:static-coordinates} for all \(P\) at once. For each original edge merge the sorted membership
lists of its endpoints. Their symmetric difference lists the cuts it crosses and identifies
the endpoint in each cut. Add the edge weight to each such \(W_i\). The lists have
length \(O(h^2)\) and the sums use \(O(h)\) bits.
\end{proof}

Only absolute potential differences enter the bound in~\eqref{eq:static-coordinates}, so we may ignore edge directions
when building the cuts. The signs reappear in \(B_e^\top P\) in the objective.
We use the guarantee only for \(Y-P_0\). Thus the initial weights suffice throughout the phase.

Apply Lemma~\ref{lem:rows} with weights \(a_e^-\) between \(a_e/2\) and \(a_e\).
Rounding down preserves the bound on total variation. Each cut occurs in a vertex
list, so there are \(O(sh^2)\le D\) cuts. Pad with unused coordinates. For
\(v\in\mathbb R^D\), sum over the actual cuts to define
\[
 P(v)=P_0+\sum_i\frac{v_i}{W_i}
   \bigl(\mathbf1_{S_i}-\mathbf1_{\{r\in S_i\}}\mathbf1\bigr).
\]
The lists at \(u\) and \(r\) suffice to evaluate \(P(v)_u\). The subtraction
keeps \(P(v)_r=0\) and cancels in edge differences, so the normalized drops satisfy
\[
 p(v)=Mv,\qquad M_{ei}=\frac{a_e B_e^\top\mathbf1_{S_i}}{W_i},
 \qquad \sum_e|M_{ei}|=\frac{\sum_{e\in\partial S_i}a_e}{W_i}\le 2 .
\]
Unused columns of \(M\) are zero. The factor of two comes from \(a_e<2a_e^-\).
Thus the probabilities \(|M_{ei}|/4\) in Section~\ref{sec:steps} sum to at most
\(1/2\) even if every edge crosses cut \(i\).

Row \(e\) lists the \(O(h^2)\) cuts crossed by \(e\). It suffices both to evaluate
\(p_e(v)\) and to update all stored derivatives to which \(e\) contributes.

\Needspace{12\baselineskip}
\subsection{A penalty for large relative flows}\label{sec:penalty}

Adding \(\delta\) to one cut coordinate changes the vector of
normalized drops by at most \(2|\delta|\) in \(\ell_1\).
To bound the change in the relative flow \(X_e(P)/a_e=1+j(p_e)\),
we also need a bound on \(j'(p_e)=1/(1-p_e)^2\). For \(p_e<1-\sigma/2\)
this derivative is at most \(4/\sigma^2\).

Even the target drop \(q_e\) can exceed \(1-\sigma/2\). At the potential
\((1-\sigma)Y+\sigma P_0\), however, every drop satisfies
\((1-\sigma)q_e<1-\sigma\). By convexity of \(V\) and~\eqref{eq:gap-tangent},
\[
 V\bigl((1-\sigma)Y+\sigma P_0\bigr)-V_*
 \le \sigma\bigl(V(P_0)-V_*\bigr)\le\sigma G .
\]

For \(p_e(v)<1\) on every edge, define
\[
 f(v)=V(P(v))+\sum_e Z(p_e(v)),
\]
where \(Z\) is convex, nonnegative and nondecreasing. We require
\[
 Z(p)=0\quad (p\le1-\sigma),\qquad Z(1-\sigma/2)>N^2 .
\]
The first condition leaves the value at the comparison potential
unchanged. The second ensures that any \(v\) with \(f(v)-V_*<N^2\)
satisfies \(p_e(v)<1-\sigma/2\) on every edge, since
\(Z(p_e(v))\le f(v)-V_*\). We measure the gap throughout from the
minimum \(V_*\) of the unpenalized objective.

We also need to bound the change in the slope \(j(p)+Z'(p)\) between
successive readings of an edge. We have bounded \(j'\) away from the
pole. For the penalty we allow \(Z'\) to be large, provided \(1+Z'\)
changes by at most a factor of two over a sufficiently short interval.

Choose \(\kappa=\Theta(h/\sigma)\).%
\footnote{Take \(\kappa=\lceil 2^{20}h/\sigma\rceil_2\), where
\(\lceil\cdot\rceil_2\) rounds up to a power of two.
Linear interpolation keeps \(Z'\) rational at rational drops.
Appendix~\ref{sec:bits} gives the finite-precision implementation.}
Set \(Z(p)=0\) for \(p\le1-\sigma\). Above this threshold we want \(1+Z'\)
to double every \(1/\kappa\) units. Linearly interpolate \(2^s-1\) between
successive nonnegative integers, writing \(E\) for the interpolant. Thus
\begin{equation}\label{eq:phase-penalty}
 E(s)=2^{\lfloor s\rfloor}(1+s-\lfloor s\rfloor)-1,\qquad
 Z'(p)=E\bigl(\kappa(p-1+\sigma)\bigr)\quad(p\ge1-\sigma).
\end{equation}
This defines a continuous nondecreasing derivative, with \(Z'(1-\sigma)=0\).
The linear pieces on consecutive intervals differ by a factor of two
after translation. Thus for \(p\ge1-\sigma\),
\(1+Z'(p+1/\kappa)=2(1+Z'(p))\). By monotonicity,
\[
 |p-p'|\le1/\kappa\quad\Longrightarrow\quad
 1+Z'(p')\le 2(1+Z'(p))
\]
even when the interval crosses \(1-\sigma\).
The two thresholds are \(\sigma/2\) apart, enough for
\(\lfloor\kappa\sigma/2\rfloor\) doublings. Integrating over the
last interval of length \(1/\kappa\) gives
\(Z(1-\sigma/2)>N^2\) (Appendix~\ref{sec:local-bounds}).

At a trial point \(y\), write \(g=\nabla f(y)\). The derivative of
\(V\) along \(\mathbf1_{S_i}\) is the excess net inflow into \(S_i\).
Adding a constant to every potential leaves \(V\) unchanged since
\(B^\top\mathbf1=0\) and \(d\perp\mathbf1\). Using
\(X_e(P)-a_e=a_ej(p_e)\) gives
\begin{equation}\label{eq:phase-gradient}
  g_i=\frac{(Ba-d)(S_i)}{W_i}
     +\sum_e M_{ei}\bigl(j(p_e(y))+Z'(p_e(y))\bigr).
\end{equation}
The first term is independent of \(y\). In the analysis we may write
it as \(-\sum_e M_{ei}j(q_e)\) since \(d=BX(Y)\).
Only edges crossing \(S_i\) contribute to the sum. A column of \(M\) can have
as many entries as there are edges, even though each row has only \(O(h^2)\)
nonzero entries.

\Needspace{14\baselineskip}
\subsection{The flow error after shifting the comparison point}\label{sec:gap}

The comparison potential \((1-\sigma)Y+\sigma P_0\) has objective gap
at most \(\sigma G\), but its flow on an edge is at most \(a_e/\sigma\)
even when the target flow \(a_e/(1-q_e)\) is much larger.
We show that evaluating the tangent plane at this potential still
gives a bound on the symmetric error with respect to \(X(Y)\).

\begin{proof}[Proof of Theorem~\ref{thm:reduction}]
Building the lists and the affine maps costs \(\widetilde O(D)\) by
Lemma~\ref{lem:rows}. Convexity and differentiability of \(f\) follow from those of
\(V\) and \(Z\), and \(f(0)-V_*=V(P_0)-V_*\le J(P_0)\le G\).
On the success event of the lemma, apply~\eqref{eq:static-coordinates} to
\((1-\sigma)(Y-P_0)\). Grounding at \(r\) and padding with zeros gives \(U\) with
\(P(U)=(1-\sigma)Y+\sigma P_0\) and
\[
  \|U\|_1\le\Gamma(1-\sigma)\sum_e a_e^-|B_e^\top(Y-P_0)|
  \le \Gamma\sum_e|q_e|\le2\Gamma Dt .
\]
Take \(R=\max\{1,2\Gamma\}\), since \(Dt=\sqrt{DG}\). The penalty vanishes
at \(U\), so \(f(U)-V_*\le\sigma G\) by Section~\ref{sec:penalty}.

It remains to bound the error edge by edge. Write \(p=p_e(v)\), \(q=q_e\),
\(u=p_e(U)=(1-\sigma)q\) and \(s_e=(1-p)/(1-q)\).
We may drop the nonnegative contribution \(Z(p)+D_Z(u,p)\).

If \(s_e\ge2/3\), the gap alone suffices. Integrate \(\phi'(w)=(w-1)/w\)
between \(1\) and \(s_e\), bounding the denominator by \(\max\{1,s_e\}\), to get
\[
 V_e(p)=\phi(s_e)\ge\frac{(s_e-1)^2}{2\max\{1,s_e\}}
 =\frac{\min\{1,s_e\}}{2}J_e(P(v))\ge\tfrac13 J_e(P(v)).
\]
If \(s_e<2/3\), the trial flow exceeds the target by a factor of more than \(3/2\).
Then \(p-q>(1-q)/3\). Since \(\sigma\le1/6\), we have \(u-q=-\sigma q\le\sigma(1-q)\le(p-q)/2\).
Thus the shift from \(q\) to \(u\) leaves at least half the distance to \(p\).
Expanding the tangent error and using~\eqref{eq:link-error} gives
\[
 V_e(p)+D_{V_e}(u,p)=V_e(u)+(p-u)(j(p)-j(q))\ge\tfrac12 J_e(P(v)).
\]
Summing proves the theorem.
\end{proof}

It now suffices to find a trial point \(y\) with
\(f(y)-V_*+D_f(U,y)\le G/64\). Theorem~\ref{thm:reduction} then gives
\(J(P(y))\le3G/64<G/4\).

\clearpage
\section{Convex optimization in cut coordinates}\label{sec:updates}

\begingroup
\setlength{\skip\footins}{20pt plus 2pt minus 2pt}
\begin{proofoutline}
\outlinegoal Reduce the flow error to at most \(G/4\) in \(\widetilde O(D)\) work (Theorem~\ref{thm:phase}).
\item We apply linear coupling to \(f\) plus the error in its tangent approximation.
One sampled edge suffices to estimate a partial derivative of this sum (\S\ref{sec:coupling}).
\item The coordinate step and the refresh together offset the variance term
(Lemma~\ref{lem:tangent-transfer}). Summing over the run bounds both the average trial
error and the accumulated variance~\eqref{eq:noise-stop}.
\item We sample each edge often enough to keep its stored slope accurate (\S\ref{sec:anchor}).
\item One scale factor lets us interpolate without visiting all \(D\) coordinates (\S\ref{sec:work}).
\end{proofoutline}

\noindent
Theorem~\ref{thm:reduction} bounds \(J(P(y))\) by three times the \emph{trial error}
\[
 \mathcal T(y)=f(y)-V_*+D_f(U,y)
             =f(U)-V_*+\langle\nabla f(y),y-U\rangle .
\]
We cannot evaluate \(\mathcal T(y)\) without \(U\) and \(V_*\). We bound its average and save \(P(y)\)
at a uniformly chosen iteration \(k_*\).

\begin{theorem}\label{thm:convergence}
Assume the hypotheses of Theorem~\ref{thm:reduction} and the success event of Lemma~\ref{lem:rows}.
Run \algref{refine} with the parameters of Section~\ref{sec:anchor}.%
\footnote{We work in exact arithmetic. Appendix~\ref{sec:bits} treats the
finite-precision implementation of Section~\ref{sec:work}.}
With probability at least \(1-O(\sigma)\), the algorithm completes
\(T=\widetilde O(D)\) iterations and returns \(P(y_{k_*})\) with
\(\mathcal T(y_{k_*})\le G/64\). At every iteration boundary on this event, the potential
\(\Psi_k\) in~\eqref{eq:energy} is at most \(QG\) and each drop is within \(r_{\max}\) of its stored value.
\end{theorem}

\subsection{Linear coupling with a doubled correction}\label{sec:coupling}

To compute \(\partial_i f\) from~\eqref{eq:phase-gradient} we need a slope for every edge
crossing cut \(i\). Up to an affine term, \(f(v)\) is a sum of \(\psi(p_e(v))\), where
\[
 p_e(v)=(Mv)_e,\qquad
 \psi(p)=-p-\ln(1-p)+Z(p),\qquad \psi'(p)=j(p)+Z'(p).
\]
Katyusha~\cite{Katyusha} uses a common snapshot for variance reduction.
Here, following SAGA~\cite{SAGA}, we store the slope \(\psi'(p_e^0)\), where \(p_e^0\)
is the drop at the last refresh of \(e\). Replacing each edge term by its tangent there
gives an affine approximation \(\mathcal A_k\) to \(f\).
At a trial point \(y\), put \(g=\nabla f(y)\) and \(\bar g=\nabla\mathcal A_k\).
The correction to the stored derivative on cut \(i\) is
\[
 g_i-\bar g_i=\sum_e M_{ei}\Delta_e,\qquad
 \Delta_e=\psi'(p_e(y))-\psi'(p_e^0).
\]
Suppose the two edges crossing \(i\) contribute \(10\) and \(-10\) to this sum.
The stored derivative is exact. Yet estimating the sum by twice a uniformly
chosen summand gives \(20\) or \(-20\), with variance \(400\).

There is no such cancellation in the approximation error \(f-\mathcal A_k\).
By convexity, each edge contributes a nonnegative gap to the sum
\[
 \mathcal R_k(v)=f(v)-\mathcal A_k(v)
 =\sum_e\mathcal R_{k,e}(v),\qquad
 \mathcal R_{k,e}(v)=D_\psi(p_e(v),p_e^0)\ge0 .
\]
For a cut \(i\) of sampling weight \(\ell_i\), the proof of Lemma~\ref{lem:tangent-transfer}
bounds the variance of our estimate of \(g_i-\bar g_i\) by \(\ell_i\mathcal R_k(y)/5\).
This suggests applying linear coupling to the sum
\begin{equation}\label{eq:frozen-gradient}
  \keyequation{The augmented objective}{%
    F_k(v)=f(v)+\mathcal R_k(v)=2f(v)-\mathcal A_k(v).%
  }{eq:frozen-gradient}
\end{equation}%
\bookmark[dest=panel.eq:frozen-gradient,level=3]{(\theequation)\space The augmented objective}

\paragraph{Estimating a partial derivative.}
Fix a trial point \(y\) and a cut \(i\). Draw at most one
edge, giving each crossing edge probability \(\pi_{ei}>0\). With the remaining
probability draw a null edge and set \(C=0\). For a crossing edge \(e\), take
\[
 C=\frac{M_{ei}\Delta_e}{\pi_{ei}},\qquad
 \mathbb E_k[C\mid i]=g_i-\bar g_i=\partial_i\mathcal R_k(y).
\]
Here \(\mathbb E_k\) conditions on the history before the draws in iteration \(k\).
Adding \(C\) to \(\bar g_i\) estimates \(g_i\). The same \(C\) estimates
\(\partial_i\mathcal R_k(y)\), so we simply add it again.
\begin{equation}\label{eq:estimate}
  \keyequation{The doubled correction}{%
    \widehat g_i=\bar g_i+2C,\qquad
 \mathbb E_k[\widehat g_i\mid i]
 =g_i+\underbrace{(g_i-\bar g_i)}_{\partial_i\mathcal R_k(y)}
 =\partial_i F_k(y).%
  }{eq:estimate}
\end{equation}%
\bookmark[dest=panel.eq:estimate,level=3]{(\theequation)\space The doubled correction}

\endgroup
\paragraph{The coupled step.}
As in linear coupling~\cite{AO}, we interpolate between a gradient
iterate \(x\) and a mirror iterate \(z\). Write \(z_i=Z_m(\omega_i)\),
where \(Z_m\) is an increasing bijection of the real line fixing zero.
In iteration \(k\), write \(\lambda=\lambda_k\) and form the trial point
\[
 y=\frac{x+\lambda z}{1+\lambda},\qquad y-x=\lambda(z-y).
\]
Give each cut a positive sampling weight \(\ell_i\), and let \(L\)
bound their sum. Draw \(i\) with probability \(\ell_i/L\), then draw
the edge as above. Using the same estimate in both steps gives
\[
 a=-\widehat g_i/\ell_i,\qquad b=\lambda La,\qquad
 x'=y+a\mathbf e_i,\qquad \omega'=\omega+b\mathbf e_i .
\]
On a null cut we set \(a=b=0\) and only interpolate. Write \(a_k\) for the increment \(a\)
at step \(k\). The factor \(\ell_i\) in the sampling probability cancels the denominator in \(a\), giving
\begin{equation}\label{eq:mean-steps}
 \mathbb E_k[x'-y]=-\frac1L\nabla F_k(y),\qquad
 \mathbb E_k[\omega'-\omega]=-\lambda\nabla F_k(y).
\end{equation}

\paragraph{The refresh.}
We read the slope at \(p_e(y)\) to form the correction. After taking
the step we replace the tangent on this same edge by the tangent at
\(p_e(x')=p_e(y)+M_{ei}a\). Its error at \(x'\) becomes zero. All
other tangents stay fixed. Consequently,
\begin{equation}\label{eq:reset}
 F_{k+1}(x')=F_k(x')-\mathcal R_{k,e}(x').
\end{equation}
If no edge was drawn we leave the table unchanged and take
\(\mathcal R_{k,e}\equiv0\) for the null edge.

\begin{listing}{refine}{PotentialRefinement}{\(\Phase(P_0,d,G)\) for fixed offsets and net inflows}
\pc{0}{Construct the cuts. Set \(x=\omega=z=0\). Refresh all edges and compute all cut weights.\noteat{Cuts}{sec:coordinates}\label{line:rows}}
\pc{0}{Choose \(k_*\) uniformly from \(\{0,\ldots,T-1\}\), independently of the iteration draws.}
\pc{0}{\textbf{for} \(k=0,\ldots,T-1\) \textbf{do}}
\pc{1.2}{Set \(y=(x+\lambda_k z)/(1+\lambda_k)\). If \(k=k_*\), save \(P(y)\).\noteat{Interpolation}{sec:work}\label{line:output}}
\pc{1.2}{Draw \(i\) with probability \(\ell_i/L\). On a null cut, set \(x\gets y\) and \textbf{continue}.\hfill{\footnotesize\color{black!70}\(\triangleright\)~Weights \eqref{eq:ell}}}
\pc{1.2}{Draw \(e\) with probabilities \(\pi_{ei}\). Use~\eqref{eq:estimate} (\(C=0\) on a null edge). Set \(a=-\widehat g_i/\ell_i\), \(b=\lambda_k La\).\noteat{Edges}{sec:anchor}}
\pc{1.2}{Set \(x\gets y+a\mathbf e_i\), \(\omega_i\gets\omega_i+b\), \(z_i\gets Z_m(\omega_i)\).}
\pc{1.2}{If \(e\) was drawn, refresh it at the updated \(x\) and recompute \(\ell_j\) for \(M_{ej}\ne0\). Always recompute \(\ell_i\).}
\pc{0}{\textbf{return} the saved potential.}
\end{listing}

\subsection{Proof of convergence}\label{sec:points}

On a fixed cut, doubling the correction quadruples its variance.
To see why we can afford this, consider an edge for which \(C^2/\ell_i\)
is large. Its stored tangent must lie well below the edge term at \(y\).
We refresh at \(x'\), so we erase only the gap that remains there.
If the gap has already shrunk substantially, the coordinate step itself
must have been large.

\begin{lemma}[Descent after a refresh]\label{lem:tangent-transfer}
Fix the state and a sampled cut \(i\) with \(\ell_i>0\).
Let \(a=-\widehat g_i/\ell_i\),
\(x'=y+a\mathbf e_i\), and refresh the sampled edge at \(x'\).
Suppose every possible step stays in the domain and satisfies
\[
 F_k(x')\le F_k(y)+\partial_i F_k(y)a+\tfrac12\ell_i a^2 .
\]
For each edge crossing \(i\), suppose \(\pi_{ei}\ge |M_{ei}|/4\)
and \(\psi'\) is \(L_e\)-Lipschitz between \(p_e^0\) and \(p_e(y)\),
with \(0<L_e\le\ell_i/160\). Then
\begin{equation}\label{eq:variance}
 \mathbb E_k[F_{k+1}(x')-F_k(y)\mid i]
 \le-\tfrac14\mathbb E_k[\ell_i a^2\mid i].
\end{equation}
\end{lemma}

\begin{proof}
With the state and cut fixed, only the edge is random. Write \(g_i^F=\partial_i F_k(y)\) and
\(I=\ell_i a^2=\widehat g_i^2/\ell_i\). By~\eqref{eq:estimate},
\[
 \mathbb E a=-g_i^F/\ell_i,\qquad
 \ell_i\mathbb E I=(g_i^F)^2+4\operatorname{Var}(C).
\]
Combining the quadratic bound with the refresh~\eqref{eq:reset} gives
\begin{equation}\label{eq:descent}
 \begin{aligned}
 \mathbb E[F_{k+1}(x')-F_k(y)]
 &\le g_i^F\mathbb E a+\tfrac12\mathbb E I-\mathbb E\mathcal R_{k,e}(x')\\
 &=-\underbrace{\tfrac12\mathbb E I}_{\text{coordinate decrease}}
       +\underbrace{\frac{4\operatorname{Var}(C)}{\ell_i}}_{\text{sampling variance}}
       -\underbrace{\mathbb E\mathcal R_{k,e}(x')}_{\text{refresh decrease}}.
 \end{aligned}
\end{equation}
Since \(\operatorname{Var}(C)\le\mathbb E C^2\), it suffices to bound
\(4C^2/\ell_i\) by the gap at \(x'\) plus \(I/4\) on each draw.

First consider the gap at \(y\). As Figure~1 shows,
\(\mathcal R_{k,e}(y)\) is the area between \(\psi'\) and the stored slope
from \(p_e^0\) to \(p_e(y)\). Moving back from \(p_e(y)\) towards \(p_e^0\),
the separation decreases from \(|\Delta_e|\) at a rate of at most \(L_e\).
Thus the area contains a triangle of height \(|\Delta_e|\) and base
\(|\Delta_e|/L_e\). Since \(|C|\le4|\Delta_e|\) and \(L_e\le\ell_i/160\),
\[
 \mathcal R_{k,e}(y)\ge\frac{\Delta_e^2}{2L_e}
       \ge\frac{C^2}{32L_e}\ge\frac{5C^2}{\ell_i}.
\]
In particular, \(\operatorname{Var}(C)\le\mathbb E C^2\le
(\ell_i/5)\mathbb E\mathcal R_{k,e}(y)\le
(\ell_i/5)\mathcal R_k(y)\), since the gaps are nonnegative.

We need only \(4C^2/\ell_i\) in~\eqref{eq:descent}. The extra \(C^2/\ell_i\)
lets us pass from \(y\) to \(x'\). By convexity,
\[
 \mathcal R_{k,e}(x')\ge \mathcal R_{k,e}(y)+M_{ei}\Delta_e a
 \ge 5C^2/\ell_i+\pi_{ei}Ca .
\]
Using \(|\pi_{ei}Ca|\le |Ca|\le C^2/\ell_i+I/4\) gives
\begin{equation}\label{eq:transfer}
  \keyequation{The refresh inequality}{%
    \frac{4C^2}{\ell_i}\le \mathcal R_{k,e}(x')+\tfrac14 I .%
  }{eq:transfer}
\end{equation}%
\bookmark[dest=panel.eq:transfer,level=3]{(\theequation)\space The refresh inequality}
This also holds on a null edge, where \(C=0\). Since~\eqref{eq:transfer}
holds on each draw, we can use the same sample for the step and the refresh.
Taking expectations and substituting in~\eqref{eq:descent} leaves a decrease of at least
\(\mathbb E I/2-\mathbb E I/4=\mathbb E I/4\).
\end{proof}

\begin{center}
\begin{tikzpicture}[font=\small, line join=round, line cap=round,
  baselight/.style={draw=black!50,line width=.45pt},
  curve/.style={draw=teal!70!black,line width=1pt}]
\colorlet{stored}{blue!55!black}
\colorlet{erased}{orange!60!red!77!black}
\begin{scope}[x=8.2cm,y=6cm]
 \draw[baselight,->] (0,0) -- (.716,0) node[right] {\(p\)};
 \draw[baselight,->] (0,-.03) -- (0,.445);
 \draw[baselight,dashed] (.2,0)--(.2,.02314355) (.44,0)--(.44,.08314355) (.6,0)--(.6,.12314355);
 \draw[curve,domain=0:.66,samples=100] plot (\x,{-\x-ln(1-\x)});
 \draw[stored,line width=.7pt] (.04,-.01685645)--(.735,.15689355);
 \draw[teal!70!black,line width=1.15pt] (.6,.12314355)--(.6,.31629073);
 \draw[erased,line width=2pt] (.44,.08314355)--(.44,.13981850);
 \fill[stored] (.2,.02314355) circle(1.4pt);
 \fill[erased] (.44,.08314355) circle(1.7pt) (.44,.13981850) circle(1.7pt);
 \fill[teal!70!black] (.6,.31629073) circle(1.35pt) (.6,.12314355) circle(1.35pt);
 \node[teal!70!black,anchor=west,inner sep=1pt] at (.614,.215) {\(\mathcal R_{k,e}(y)\)};
 \node[erased] at (.22,.245) {\(\mathcal R_{k,e}(x')\)};
 \draw[erased,->,line width=.55pt] (.306,.232) .. controls (.363,.228) and (.403,.186) .. (.431,.154);
 \node at (.167,.366) {\(\psi(p)\)};
 \draw[baselight,->] (.235,.36)--(.491,.195);
 \node[stored,font=\footnotesize,anchor=west] at (.616,.066) {Stored tangent};
 \draw[stored,->,line width=.45pt] (.684,.098)--(.677,.134);
 \node[below=2pt] at (.2,0) {\(p_e^0\)};
 \node[below=2pt] at (.44,0) {\(p_e(x')\)};
 \node[below=2pt] at (.6,0) {\(p_e(y)\)};
\end{scope}
\begin{scope}[shift={(7.9cm,0)},x=8.2cm,y=1.68cm]
 \fill[teal!13] (.2,0) -- plot[domain=.2:.6,samples=65] (\x,{\x/(1-\x)-.25}) -- (.6,0) -- cycle;
 \fill[teal!40] (.4,0)--(.6,1.25)--(.6,0)--cycle;
 \draw[baselight,->] (0,0) -- (.716,0) node[right] {\(p\)};
 \draw[baselight,->] (0,-.1) -- (0,1.6);
 \draw[curve,domain=.2:.64,samples=100] plot (\x,{\x/(1-\x)-.25});
 \draw[dashed,stored] (.4,0)--(.6,1.25);
 \draw[teal!70!black,line width=1.15pt] (.6,1.25)--(.6,0) node[midway,right] {\(\lvert\Delta_e\rvert\)};
 \node[anchor=west,inner sep=0pt] at (.04,1.4) {\(\psi'(p)-\psi'(p_e^0)\)};
 \draw[baselight,->] (.24,1.22)--(.44,.57);
 \fill[teal!70!black] (.2,0) circle(1.35pt) (.6,1.25) circle(1.35pt);
 \node[below=2pt] at (.2,0) {\(p_e^0\)};
 \draw[stored,<->,line width=.5pt] (.4,-.065)--(.6,-.065)
      node[midway,below=0pt] {\(\lvert\Delta_e\rvert/L_e\)};
 \node[anchor=north west,yshift=-2pt,xshift=-3pt] at (.6,0) {\(p_e(y)\)};
\end{scope}
\end{tikzpicture}

\begin{minipage}{.97\linewidth}\small
\textbf{Figure 1.} The refresh erases the orange gap at \(x'\). The green gap at \(y\)
equals the shaded area on the right, which contains a triangle of area \(\Delta_e^2/(2L_e)\).
For illustration we take \(p_e^0=1/5\), \(p_e(x')=11/25\), \(p_e(y)=3/5\),
\(Z=0\) on this interval and \(L_e=25/4\).
\end{minipage}
\end{center}

\begin{proof}[Proof of Theorem~\ref{thm:convergence}]
Recall that \(\mathcal T(y)=f(U)-V_*+\langle\nabla f(y),y-U\rangle\).
We first show how linear coupling produces the direction \(y-U\).
Write \(g^F=\nabla F_k(y)\). By convexity and the interpolation rule,
\[
 F_k(y)-F_k(x)\le\langle g^F,y-x\rangle
                 =\lambda\langle g^F,z-y\rangle .
\]
To replace \(z\) by \(U\) on the right, we need to add
\(-\lambda\langle g^F,z-U\rangle\). By~\eqref{eq:mean-steps},
\(-\lambda g^F\) is the mean change in \(\omega\). We therefore choose the mirror potential to have
gradient \(z-U\). Integrating one coordinate at a time gives
\[
 \Phi(\omega)=\sum_i\int_{\omega_i^*}^{\omega_i}(Z_m(s)-U_i)\,ds,
 \qquad Z_m(\omega_i^*)=U_i .
\]
Since \(Z_m\) is increasing, \(\Phi\) is nonnegative.

Write \(I_k=\ell_i a^2\) for the energy of the step, zero on a null cut.
Lemma~\ref{lem:tangent-transfer} gives us a decrease of \(\mathbb E_k I_k/4\).
Half suffices to cover the curvature of \(\Phi\). We will use the other half to bound
the accumulated variance, so we keep track of it in the potential
\[
 \Psi_k=F_k(x)-V_*+\Phi(\omega)+\tfrac18\sum_{j<k}I_j .
\]
All three terms are nonnegative. Our bounds are local. With \(Q,r_{\max}\) as in
Section~\ref{sec:anchor}, assume that through the start of this step,
\begin{equation}\label{eq:energy}
 \Psi_k\le QG,\qquad
 |r_e|=|p_e(x)-p_e^0|\le r_{\max}\quad\text{for every edge }e .
\end{equation}
The estimates for step \(k\) use~\eqref{eq:energy} only through time \(k\), even if a bound fails at \(k+1\).
Lemma~\ref{lem:local} verifies the sampling probabilities and the hypotheses of Lemma~\ref{lem:tangent-transfer}
and gives the mirror curvature bound
\[
 \Phi(\omega')-\Phi(\omega)\le\langle z-U,\omega'-\omega\rangle+I_k/8 .
\]
We can now add up the changes due to interpolation, the mirror step
and the coordinate step with its refresh. By~\eqref{eq:mean-steps} and Lemma~\ref{lem:tangent-transfer},
\[
\begin{aligned}
 F_k(y)-F_k(x)&\le\phantom{-}\lambda\langle g^F,z-y\rangle,\\
 \mathbb E_k[\Phi(\omega')-\Phi(\omega)]
 &\le-\lambda\langle g^F,z-U\rangle+\tfrac18\mathbb E_k I_k,\\
 \mathbb E_k[F_{k+1}(x')-F_k(y)]&\le-\tfrac14\mathbb E_k I_k .
\end{aligned}
\]
On adding, the terms in \(z\) cancel and the two terms in \(I_k\) combine to
\(-\mathbb E_k I_k/8\). Moving this term to the left gives
\begin{equation}\label{eq:combined}
 \mathbb E_k[\Psi_{k+1}]-\Psi_k
 \le-\lambda\langle\nabla F_k(y),y-U\rangle .
\end{equation}

\pagebreak
We now have the direction \(y-U\), but the derivative in~\eqref{eq:combined}
is that of \(F_k\). To recover the trial error, write \(F_k=f+\mathcal R_k\).
Then
\[
 \langle\nabla F_k(y),y-U\rangle
 =\mathcal T(y)-(f(U)-V_*)+\langle\nabla\mathcal R_k(y),y-U\rangle .
\]
A bound on the value of \(\mathcal R_k(y)\) alone would not suffice here.
Lemma~\ref{lem:slopes} in Section~\ref{sec:anchor} bounds the error in the directional derivative,
\[
 |\langle\nabla\mathcal R_k(y),y-U\rangle|\le\sigma G+\tfrac12\mathcal T(y).
\]
Since \(f(U)-V_*\le\sigma G\), the inner product in~\eqref{eq:combined} is at least
\(\mathcal T(y)/2-2\sigma G\). For \(1/(2L)\le\lambda_k\le1/L\) this gives%
\footnote{In exact arithmetic \(2\sigma G/L\) suffices in~\eqref{eq:noise-step}.
We leave room for rounding in Appendix~\ref{sec:bits}.}
\begin{equation}\label{eq:noise-step}
 \mathbb E_k[\Psi_{k+1}]+\frac{\mathcal T(y)}{4L}
 \le\Psi_k+\frac{3\sigma G}{L}.
\end{equation}

Write \(T=QL\), where Section~\ref{sec:anchor} chooses \(Q\) so that
\(\Psi_0\le Q\sigma G\). Both bounds in~\eqref{eq:energy} hold initially.
Let \(T'\) be the first index at which either fails, or \(T\) if neither
fails earlier. We stop at \(T'\) only in the analysis. The algorithm never
evaluates \(\Psi_k\).

We include every step \(k<T'\), even the step that causes a violation.
Thus the event \(k<T'\) is determined before the draws in step \(k\).
Multiplying~\eqref{eq:noise-step} by \(\mathbf1_{\{k<T'\}}\),
taking expectations and summing gives
\[
 \mathbb E\left[\Psi_{T'}+\frac1{4L}\sum_{k<T'}\mathcal T(y_k)\right]
 \le\Psi_0+3Q\sigma G\le4Q\sigma G .
\]
The first term already accounts for the variance on \emph{every} cut.
Indeed, a step on cut \(i\) has energy \(\widehat g_i^2/\ell_i\) and occurs
with probability \(\ell_i/L\). Hence
\[
 L\mathbb E_k I_k
 =\sum_i\mathbb E_k[\widehat g_i^2\mid i]
 =\|\nabla F_k(y)\|_2^2+\sum_i\operatorname{Var}_k(\widehat g_i\mid i).
\]
Using \(\Psi_{T'}\ge\sum_{k<T'}I_k/8\) and \(T=QL\), we conclude that
\begin{equation}\label{eq:noise-stop}
  \keyequation{Trial error and accumulated variance}{%
    \frac1T\,\mathbb E\sum_{k<T'}
      \left(\mathcal T(y_k)+\frac12\sum_i
       \operatorname{Var}_k(\widehat g_i\mid i)\right)
    \le16\sigma G .%
  }{eq:noise-stop}
\end{equation}%
\bookmark[dest=panel.eq:noise-stop,level=3]{(\theequation)\space Trial error and accumulated variance}
A single interpolation can still make many stored slopes inaccurate.
Yet the variances of \(C\) sum to at most \(8T\sigma G\) in expectation over
all cuts and included steps, since \(\operatorname{Var}_k(\widehat g_i\mid i)=4\operatorname{Var}_k(C\mid i)\).

It remains to check that we complete all \(T\) steps and save a good trial.
Markov's inequality gives \(\Pr\{\Psi_{T'}>QG\}\le4\sigma\).
By Lemma~\ref{lem:drift}, the drop bound fails at \(T'\) with probability at most \(\sigma\).

Saving a trial affects neither the updates nor the stopping decision.
With the schedule \((\lambda_k)\) fixed independently of the draws and
of \(k_*\), the saved index is uniform even given the stopped trajectory.
By~\eqref{eq:noise-stop},
\[
 \Pr\{k_*<T',\ \mathcal T(y_{k_*})>G/64\}
 \le\frac{64}{TG}\,\mathbb E\sum_{k<T'}\mathcal T(y_k)\le1024\sigma .
\]
Outside these three events, all steps are included and the saved trial
has error at most \(G/64\).
\end{proof}

\clearpage
\subsection{Choosing the mirror map and the sampling weights}\label{sec:anchor}\label{sec:steps}\label{sec:algorithm-coupling}

To finish in \(T=QL=\widetilde O(D)\) iterations, we need a mirror map with
\(\Psi_0\le Q\sigma G\) for polylogarithmic \(Q\). We also need sampling weights
large enough to keep the stored slopes accurate, yet small enough that
their sum stays below \(L=\widetilde O(D)\).

\paragraph{The mirror map.}
Recall that \(t=\sqrt{G/D}\) and \(\|U\|_1\le RDt\).
A single coordinate of \(U\) could have magnitude \(RDt\).
To reach it with a dual coordinate of order \(t\log(1+RD)\),
we use the same interpolant \(E\) as in~\eqref{eq:phase-penalty} to set
\[
 Z_m(\omega_i)=t\,\operatorname{sgn}(\omega_i)E(|\omega_i|/t).
\]
Each increase of \(t\) in \(|\omega_i|\) doubles
\(\mu_i=1+|z_i|/t\). Thus \(|\omega_i^*|\le t\lceil\log_2(1+RD)\rceil\)
and
\[
 \Phi(0)\le\sum_i|\omega_i^*U_i|
 \le R\lceil\log_2(1+RD)\rceil G .
\]
Here \(Dt^2=G\). Initially the tangents are exact at zero and \(f(0)-V_*\le G\).
Taking \(H_0=1+R\lceil\log_2(1+RD)\rceil\) and \(Q\ge H_0/\sigma\)
gives \(\Psi_0\le H_0G\le Q\sigma G\).

\paragraph{The sampling weights.}
Given cut \(i\), take \(\pi_{ei}=|M_{ei}|/4\). The column bound gives
\(\sum_e\pi_{ei}\le1/2\). For an edge \(e\) write
\[
 \theta_e=\sum_i\frac{\ell_i}{L}\pi_{ei},\qquad
 \delta_e=p_e(y)-p_e(x)
   =\frac{\lambda}{1+\lambda}\sum_i M_{ei}(z_i-x_i).
\]
Here \(\theta_e\) is the probability of refreshing \(e\) in this step,
and \(\delta_e\) is the movement of its drop due to interpolation.
To limit this movement in proportion to the refresh probability,
take \(\ell_i\ge4K|x_i-z_i|/t\) for a large \(K\) chosen below. Indeed,
\[
 |\delta_e|\le\frac1L\sum_i|M_{ei}|\,|x_i-z_i|
 \le\frac{t}{K}\theta_e .
\]

Let \(\check x_i\) be the value of \(x_i\) when we last computed
\(\ell_i\). We recompute the weight whenever we select \(i\) or
refresh an edge crossing \(i\). In between, \(z_i\) stays fixed and
interpolation moves \(x_i\) towards it. Thus
\(
 |x_i-z_i|\le|\check x_i-z_i|\le|\check x_i|+|z_i|.
\)

We also need \(|a|=|\bar g_i+2C|/\ell_i\le t/K\) whichever edge we draw.
The stored derivative \(\bar g_i\) is known. To bound \(C\) we use \(w_e=1+Z'(p_e^0)\),
which controls the local curvature on edge \(e\) (Appendix~\ref{sec:local-bounds}).
Writing \(e\sim i\) for \(M_{ei}\ne0\), take
\begin{equation}\label{eq:ell}
 \ell_i=K^2+4K\Biggl(
 \underbrace{\frac{|\check x_i|+|z_i|}{t}}_{\text{interpolation}}
 +\underbrace{\frac{|\bar g_i|}{t}+\sum_{e\sim i}w_e}_{\text{coordinate step}}\Biggr).
\end{equation}
The term \(K^2\) lets us bound \(\sum_k|a_k|\) using~\eqref{eq:energy}.
For \(K=H^4\) with \(H\) a sufficiently large polynomial in \(h\),
\(L=4K^2D\) suffices.%
\footnote{Let \(s_M\) bound the number of nonzeros in a row of \(M\).
Take \(Q,H\) to be the least powers of two satisfying \(Q\ge H_0/\sigma\)
and \(H\ge2^{24}(1+h+Q+R+s_M+\kappa+\sigma^{-2})\).
Set \(r_{\max}=Ht/(2K)\). Appendix~\ref{sec:phaseparameters} ensures \(K^4\le N\).
The proof allows each of \(\pi_{ei},w_e,\ell_i\) to be increased by
a factor of at most two when computed, as in Appendix~\ref{sec:bits}.}
Take \(1/(2L)\le\lambda_k\le1/L\) as in Section~\ref{sec:points}.

\begin{lemma}\label{lem:slopes}
If~\eqref{eq:energy} holds through the start of step \(k\), then
\[
 |\langle\nabla\mathcal R_k(y),y-U\rangle|\le\sigma G+\tfrac12\mathcal T(y).
\]
\end{lemma}
\begin{proof}
By Lemma~\ref{lem:local}, \(\|y-U\|_1\le HDt\).
Put \(p=My\) and \(u=MU=(1-\sigma)q\).
The local curvature bound gives
\[
 |\Delta_e|\le H^2tw_e/K\le (4H^2t/K)(1+Z'(p_e)).
\]
Since \(\nabla\mathcal R_k(y)=M^\top\Delta\), we obtain
\[
 |\langle\nabla\mathcal R_k(y),y-U\rangle|
 \le\frac{4H^2t}{K}\biggl(\|p-u\|_1+\sum_e Z'(p_e)|p_e-u_e|\biggr).
\]
Here the choice of \(U\) in Section~\ref{sec:penalty} is essential.
We have \(Z(u_e)=0\), and \(Z'(p_e)>0\) implies \(p_e>u_e\). Hence
\[
 \sum_e Z'(p_e)|p_e-u_e|
 =\sum_e\bigl(Z(p_e)+D_Z(u_e,p_e)\bigr)\le\mathcal T(y).
\]
The two summands occur in the objective gap and the tangent error,
respectively. The column bound gives
\(\|p-u\|_1\le2\|y-U\|_1\le2HDt\). Thus
\[
 |\langle\nabla\mathcal R_k(y),y-U\rangle|
 \le\frac{4H^2t}{K}\bigl(2HDt+\mathcal T(y)\bigr)
 \le\sigma G+\tfrac12\mathcal T(y),
\]
since \(Dt^2=G\), \(t\le1\) and \(8H^3/K=8/H\le\sigma\).
\end{proof}

\begin{lemma}\label{lem:drift}
At the stopping time \(T'\) of Section~\ref{sec:points},
\(\Pr\{\max_e |r_{e,T'}|>r_{\max}\}\le\sigma\).
\end{lemma}
\begin{proof}
An edge can wait many steps for a refresh, but its expected movement is small
in proportion to its refresh probability. By Lemma~\ref{lem:local}, \(|a|\le t/K\).
Interpolation and the coordinate step together move the drop by at most
\(3t/K\) on any draw. Since \(|M_{ei}|\le4\pi_{ei}\), we have
\(\mathbb E_k|M_{ei}|\le4\theta_e\). Hence
\[
 \mathbb E_k\bigl[|\delta_e|+|M_{ei}a|\bigr]
 \le \frac{t}{K}\theta_e+\frac{4t}{K}\theta_e
 =\frac{5t}{K}\theta_e .
\]
A refresh resets \(r_e\) to zero. Otherwise \(|r_e|\) increases by at most
\(|\delta_e|+|M_{ei}a|\). To detect a large drift on even one edge, weight each discrepancy exponentially. Put
\[
 \mathcal W_e=\exp\!\left(\frac{K|r_e|}{64t}\right),\qquad
 v_e=\frac{K}{64t}\bigl(|\delta_e|+|M_{ei}a|\bigr).
\]
Then \(v_e\le3/64\) and \(\mathbb E_k v_e\le5\theta_e/64\).
A refresh reduces \(\mathcal W_e\) by \(\mathcal W_e-1\). On any other draw the
increase is at most \(\mathcal W_e(\exp(v_e)-1)\le2\mathcal W_e v_e\).
Even counting this increase on draws that refresh \(e\), we get
\[
 \mathbb E_k[\mathcal W'_e-\mathcal W_e]
 \le -\theta_e(\mathcal W_e-1)+2\mathcal W_e\,\mathbb E_k v_e\le\theta_e .
\]
Since at most one edge is refreshed, \(\sum_e\theta_e\le1\). Initially
\(\mathcal W_e=1\), so summing up to \(T'\) gives
\(\mathbb E\sum_e(\mathcal W_{e,T'}-1)\le T\).
If the drop bound fails at \(T'\), some edge has
\(\mathcal W_{e,T'}>\exp(H/128)\). Hence
\[
 \Pr\!\left\{\max_e|r_{e,T'}|>\frac{Ht}{2K}\right\}
 \le \frac{T}{\exp(H/128)-1}\le\sigma ,
\]
where the last inequality uses \(T=QL\) and
\(\ln(1+QL/\sigma)\le5h\le H/128\).

\end{proof}

\clearpage
\subsection{Implementing a phase}\label{sec:complexity}\label{sec:work}

\begin{proof}[Proof of Theorem~\ref{thm:phase}]
Writing down the trial point \(y\) at every iteration of \algref{refine} would
by itself cost \(\Theta(DT)\) operations. We need the whole vector only once,
when we save \(P(y)\). In every other iteration it suffices to read the
coordinate of the sampled cut and those of the cuts crossed by the sampled edge.

Lee and Sidford~\cite[Lemma~6]{LS} implement accelerated coordinate descent
by maintaining a change of basis for two vectors. Here a single scalar suffices.
Consider a cut \(j\) between two successive selections. Its mirror coordinate
\(z_j\) stays fixed, and each interpolation divides \(x_j-z_j\) by \(1+\lambda_k\).
Since the divisor is the same for every unselected cut, we can record all
these changes in one number. Set \(A_0=L\)
and \(A_{k+1}=(1+\lambda_k)A_k\). If we select cut \(i\), then
\[
  A_{k+1}(x'_j-z'_j)=A_{k+1}(y_j-z_j)=A_k(x_j-z_j)
  \qquad(j\ne i).
\]
Thus we store \(z_j\) and \(\xi_j=A_k(x_j-z_j)\). Whenever we need a coordinate
of the current iterate or the trial point, we read
\[
  x_j=z_j+\frac{\xi_j}{A_k},\qquad
  y_j=z_j+\frac{\xi_j}{A_{k+1}}.
\]
A null cut simply advances the counter \(k\). Otherwise we update
\(\omega_i,z_i\) and set \(\xi'_i=A_{k+1}(y_i+a-z'_i)\) once we know the step \(a\).

\paragraph{The cost of a refresh.}
A cut can cross every edge, but each edge crosses only \(O(h^2)\) cuts.
Construct the cuts by Theorem~\ref{thm:reduction} and store the nonzeros
of \(M\) by row and column. If we draw edge \(e\), its row lists precisely
the coordinates of \(y\) needed to compute \(p_e(y)\). This gives the
correction \(C\), and hence the step \(a\). The new tangent is taken at
\[
 p_e(x')=p_e(y)+M_{ei}a .
\]
A second pass over the same row replaces the contribution of \(e\) to
\(\bar g_j\) and to \(\sum_{e'\sim j}w_{e'}\) on each of these cuts.
We recompute~\eqref{eq:ell} only on these cuts and the selected cut \(i\).

Maintain a balanced tree on the cuts with weights \(\ell_i\) and a leaf for
the unused mass \(L-\sum_i\ell_i\), checked before each draw. For each cut
store a static tree on its crossing edges with weights \(\pi_{ei}\) and a leaf
for the remaining probability. In either tree, draw a uniform rank and descend
using the subtree sums.%
\footnote{Appendix~\ref{sec:bits} makes the \(\ell_i\) integral and each positive
\(\pi_{ei}\) a power of two at least \(N^{-44}\). Scale edge trees by \(N^{44}\).
The totals \(L,N^{44},T\) are powers of two, so each draw takes \(O(h)\) random bits.}
Each iteration now takes \(\operatorname{poly}(h)\) operations. Initialization
and saving the potential at the chosen iteration each cost \(\widetilde O(D)\).

\paragraph{Error and running time.}
The cut construction fails with probability at most \(N^{-10}\).
Conditional on success, use fresh randomness in \algref{refine}.
By Theorems~\ref{thm:reduction} and~\ref{thm:convergence}, except with probability
\(O(\sigma)\) both stopping bounds hold throughout and the saved trial satisfies
\(J(P(y))\le3\mathcal T(y)\le3G/64\).
Appendix~\ref{sec:bits} proves the same guarantee in finite precision.
Rounding preserves positive denominators and adds at most \(G/8\) to the error,
leaving it below \(G/4\).

We enforce the work and bit bounds on every run. They allow every included
step at \(\operatorname{poly}(h)\) bit operations per scalar operation.
The \(T=QL\) steps thus cost \(\widetilde O(D)\) bit operations, with failure
probability at most \(N^{-10}+1029\sigma\le h^{-6}\).
\end{proof}

\clearpage
\section{Exact recovery and maximum flow}\label{sec:recovery}

We have allowed the trial flow to violate the prescribed net inflows at every
scale. At the last scale we can correct these discrepancies using only the arcs
out of \(r\). The corrected flow will have duality gap less than \(1/(n+1)\),
small enough to round both the flow and the prices.

\subsection{Recovering an integral flow and integral prices}\label{sec:cost-recovery}

Suppose all phases succeed. At \(\tau=\tau_{\max}\),
Lemma~\ref{lem:cost-schedule} gives \(J_\tau(P)\le\epsilon_*\).
Write \(z=z_\tau\) and let \(x_i,x'_i\) be the trial flow and slack in~\eqref{eq:cost-rule}.
Set \(\varphi_v=P(v)/\tau\) on the augmented vertices.
Subtracting denominators cancels \(P(p_i)\) and gives the reduced cost
\begin{equation}\label{eq:cost-reduced}
  \widehat c_i=c_i-(B_0)_i^\top\varphi
       =\frac{1}{\tau}\left(\frac{1}{x_i}-\frac{1}{x'_i}\right).
\end{equation}
This identity holds even if \(x_i+x'_i\ne u_i\).

For any prices \(\varphi\), put
\(\mathcal L(\varphi)=b^\top\varphi+\sum_i u_i\min\{0,\widehat c_i\}\).
For every feasible flow \(w\), substitution of \(B_0w=b\) gives
\begin{equation}\label{eq:cost-dual}
  c^\top w-\mathcal L(\varphi)
    =\sum_i\left[(\widehat c_i)_+w_i+(-\widehat c_i)_+(u_i-w_i)\right].
\end{equation}
The forward direction has residual capacity \(u_i-w_i\) and reduced cost
\(\widehat c_i\). The reverse direction has capacity \(w_i\) and reduced cost
\(-\widehat c_i\). We call a direction a residual arc if its capacity is positive.
Thus \(\mathcal L\) is a lower bound, attained exactly when every residual arc
has nonnegative reduced cost.

\paragraph{Correcting the net inflows.}
Round the trial flow to \(\widetilde x\) on the \(N^{-32}\) grid.
For each \(v\ne r\) add the deficit \((b-B_0\widetilde x)_v\) on arc \((r,v)\).
This fixes the net inflow at \(v\) without disturbing any other nonroot vertex.
The root balances by summation. Since \(b=B_0z\), each correction has magnitude
at most \(m_0\|\widetilde x-z\|_\infty\). By the choice of \(\epsilon_*\) in
Appendix~\ref{sec:parameters}, the corrected flow \(w\) stays strictly inside the box
and satisfies \(w_i\le2x_i\) and \(u_i-w_i\le2x'_i\).
By~\eqref{eq:cost-reduced} each summand in~\eqref{eq:cost-dual} is at most
\[
 \frac1\tau\max\left\{\frac{w_i}{x_i},\frac{u_i-w_i}{x'_i}\right\}\le\frac2\tau .
\]

\paragraph{Rounding the flow.}
Round \(w\) along circuits without increasing cost (Appendix~\ref{sec:parameters}, cf.~\cite[\S3.2]{KP}).
The resulting integral flow \(f\) has gap at most \(2m_0/\tau<1/(n+1)\).
A residual arc of reduced cost \(-\gamma<0\) contributes at least \(\gamma\)
to~\eqref{eq:cost-dual}, since it has capacity at least one. Thus every residual
arc has reduced cost at least \(-2m_0/\tau\).

\paragraph{Rounding the prices together.}
Rounding each price down could lower a reduced cost by almost one.
A common shift leaves reduced costs unchanged. The point is to make the
rounding errors lie in a short interval by leaving the largest gap outside it.

Sort the \(q=n+1\) fractional parts on the unit circle. A longest gap has
length at least \(1/q\). Let \(\theta\) be the first point after this gap in
increasing order modulo one. Then
\[
   \pi_v=\lfloor\varphi_v-\theta\rfloor,\qquad
   0\le\varphi_v-\theta-\pi_v\le 1-1/q .
\]
Only the difference of the two endpoint errors affects a reduced cost.
Each residual arc now has integral reduced cost at least
\(-2m_0/\tau-(1-1/q)>-1\), hence at least zero. Thus \(c^\top f=\mathcal L(\pi)\).

\clearpage
\subsection{Removing the root and verifying the answer}\label{sec:cost-remove}\label{sec:cost-time}

If the root carries no flow, restriction to the original arcs preserves feasibility
and nonnegative residual reduced costs. Otherwise we can exhibit a violating cut.
Start a search from all vertices \(v\) with \(f(v,r)>0\), of which there is at least
one by conservation at \(r\). Let \(S\) be the vertices reachable along residual
arcs of the original graph.

No \(w\in S\) can receive positive flow from \(r\). Otherwise send one unit along
a simple residual path from a starting vertex \(v\) to \(w\), allowing \(v=w\),
and subtract one on \((v,r)\) and \((r,w)\). Integrality ensures feasibility.
The path costs at most \(\sum_{i\ \mathrm{original}}u_i|c_i|=c_r-1\), whereas
the two decreases save \(2c_r\), contradicting optimality.

Every original arc leaving \(S\) is saturated and every one entering \(S\) is empty.
Writing \(u(\delta^+(S))\) for the original capacity leaving \(S\), we obtain
\begin{equation}\label{eq:cost-cut}
  \sum_{v\in S}b_v=-u(\delta^+(S))-\sum_{v\in S}f(v,r)<-u(\delta^+(S)).
\end{equation}
No original flow can have so much net outflow from \(S\).

\begin{proof}[Proof of Theorem~\ref{thm:mincost}]
Use fresh randomness in each phase. Given success so far, the next phase fails
with probability at most \(h^{-6}\). By Appendix~\ref{sec:parameters} the probability of any
failure is at most \((12h+1)51h\cdot h^{-6}<1/2\).
Check feasibility, integrality and nonnegative reduced costs on residual arcs of
the augmented solution. After expansion check the same conditions on the input.
For infeasibility check that the total demand is nonzero or verify~\eqref{eq:cost-cut}.

Restart on any invalid operation, exceeded work or bit limit, or failed check.
Every accepted answer is correct. We need at most two runs in expectation,
each costing \(m_0h^{O(1)}\) on the grouped graph. Appendix~\ref{sec:parameters}
includes input and output in the time bound.
\end{proof}

\subsection{Maximum flow}\label{sec:consequences}

\begin{corollary}[Maximum flow]\label{thm:main}
Given an \(n\)-vertex directed multigraph specified by a list of \(m\ge1\) arcs with integral
capacities in \([0,U_0]\) and distinct vertices \(s,t\), we can compute an integral maximum
\(s\)--\(t\) flow and a minimum \(s\)--\(t\) cut in
\(O(m\log^{O(1)}(nU_0))\) expected sequential time.
\end{corollary}

\begin{proof}
Set all costs and demands to zero. For each original arc \(i\) add a return arc
\((t,s)\) of capacity \(u_i\) and cost \(-1\). Their combined capacity suffices to
close any flow of nonnegative value into a circulation of cost equal to the
negative of its value. Deleting the return arcs from any circulation of cost
\(-F\) gives a flow of value \(F\). An optimum therefore gives a maximum flow.
The vertices reachable from \(s\) in its residual graph form the source side
of a minimum cut.

Separate return arcs keep the capacity bound at \(U_0\), so \(m\) stays out of
the logarithm in Theorem~\ref{thm:mincost}.%
\footnote{If \(U_0=0\) return zero flow and the cut \(\{s\}\). Otherwise relabel
the terminals and arc endpoints by a balanced tree in \(O(m\log(n+2))\) time.
There are \(2m\) arcs and at most \(\min\{n,2m+2\}\) vertices.
List the source side of the cut without scanning isolated vertices.}
\end{proof}

\begin{corollary}[Minimum-cost maximum flow]\label{thm:mcmf}
In Corollary~\ref{thm:main}, given integral costs of magnitude at most \(C_0\), we can find a cheapest
maximum flow in \(O(m\log^{O(1)}(n+U_0+C_0))\) expected time.
\end{corollary}
\begin{proof}
Keep the original costs and give each return arc cost \(-1-(n-1)C_0\).
Below maximum value, a simple residual \(s\)--\(t\) path and
an unsaturated return arc form a negative cycle. At maximum value the return cost
is fixed, so an optimum minimizes the original cost as well.
\end{proof}

\clearpage
\pdfbookmark[1]{Acknowledgement}{acknowledgement}
\section*{Acknowledgement}
The author used AI tools to help develop, draft and review this manuscript, and takes responsibility
for all content.

\pdfbookmark[1]{References}{references}

\clearpage
\appendix
\makeatletter
\newcommand{\paperPrefixsection}{\appendixname~}
\renewcommand{\@seccntformat}[1]{\csname paperPrefix#1\endcsname\csname the#1\endcsname\quad}
\makeatother

{\setlength{\abovedisplayskip}{7pt plus 2pt minus 4pt}%
 \setlength{\belowdisplayskip}{7pt plus 2pt minus 4pt}%
 \section{Parameters, local estimates and finite precision}\label{sec:technical}
\subsection{Cost scales and input size}\label{sec:parameters}

On the augmented instance let
\(b_0=2+n+m_0+\|u\|_\infty+\|c\|_\infty+\|b\|_\infty\).
Set
\[
 h=h_*+2\lceil\log_2 b_0\rceil,\qquad N=2^h,\qquad s=n+1+3m_0 .
\]
Here \(s\) counts vertices and edges after splitting. We take the least power of four
\(D\ge sh^3\). Since \(s\le3b_0\le3\sqrt N\), we have
\[
 16m_0\le sh^3\le D\le4sh^3\le12\sqrt N h^3\le N
\]
for the choice of \(h_*\) in Appendix~\ref{sec:phaseparameters}.

\paragraph{Scale endpoints.}
Set \(\tau_{\min}=N^{-4}\), \(\tau_{\max}=N^8\) and \(\epsilon_*=N^{-100}\).
Then \(\tau_{\min}F_c\le1\) for \(F_c=\sum_i u_i|c_i|\le N^3\), and
\(2m_0/\tau_{\max}<1/(n+1)\).
Round \(2/u_i\) up to the \(N^{-100}\) grid on \(p_i\).
The initial denominators differ from \(2/u_i\) by at most \(N^{-100}+\tau_{\min}|c_i|\le1/u_i\),
giving the factor of two in Lemma~\ref{lem:cost-schedule}. Since \(D\le N\), each of the
\(12h+1\) scales has at most \(51h\) phases, all with input \(G>N^{-100}\).
Taking the midpoint in~\eqref{eq:cost-compare} gives
\begin{equation}\label{eq:cost-margins}
   N^{-12}\le\frac{1/2}{2m_0+\tau F_c}\le y_{\tau,e}\le N
       \qquad(0\le\tau\le\tau_{\max}).
\end{equation}
For \(J_\tau(P)\le D\) each trial-to-target ratio and its reciprocal are at most
\(D+2\), putting both amounts in \([N^{-20},N^{20}]\).
By~\eqref{eq:cost-rule} edge differences are at most \(N^9+N^{20}\)
in magnitude, so grounding gives \(\|P\|_\infty\le2N^{21}\). Doubling and rounding
(Appendix~\ref{sec:bits}) preserve the \(N^{-2000}\) grid. Thus \(P\), the offsets and \(d\)
use \(B_{\rm in}=O(h)\) bits per entry in every phase. We check \(\|\pi\|_\infty\le N^{24}\) on recovery.

\paragraph{Final correction.}
Each trial-to-target ratio \(a\) has \((a-1)^2/a\le N^{-100}\), so \(a\le2\) and
\(|a-1|\le2N^{-50}\). Rounding \(x_i\) to the nearest multiple of \(N^{-32}\) gives
\(\|\widetilde x-z\|_\infty\le 2N^{-49}+N^{-32}\le N^{-30}\) and
\(\|w-z\|_\infty\le(m_0+1)N^{-30}<N^{-12}/4\). Integral demands preserve the grid.
Trial and corrected flows and slacks lie between \(3/4\) and \(5/4\) of the target,
so their ratios are at most \(5/3\).

\paragraph{Rounding the flow.}
Write \(w\) with denominator \(N^{32}\). While the denominator is even,
the arcs with odd numerators have even degree at each vertex by integrality of net inflows. Split them into undirected Euler circuits,
allowing loops. Add one to forward numerators and subtract one from backward ones, orienting
each circuit so cost does not increase. Net inflows and the even scaled bounds are respected.
Halve numerators and denominator. Each of the \(32h\) rounds takes linear work on \(O(h)\)-bit integers.

\paragraph{Parallel arcs.}
Grouping keeps \(m\) out of the logarithm in Theorem~\ref{thm:mincost}.
Use an arc list, a demand array and a word RAM as in that theorem.
Put \(H'=n+U_0+C_0+D_0\). A balanced tree groups arcs by endpoints and cost
in \(O((n+m)\log H')\) time since
\(n+m'\le K_0=n+n^2(2C_0+1)\). Fill groups in list order and zero discarded arcs.
Cost, net inflows and cut capacities are preserved. Each residual direction exists on its group
at the same reduced cost.

Capacities are at most \(1+2D_0+mU_0\), and \(c_r\le1+mU_0C_0\) in
Section~\ref{sec:cost-augment}. Thus \(h=O(\log(H'+m))\), so expansion and
verification use constant-word sums and \(O(n+m)\) time. Put
\(r_*=\max\{1,m/K_0\}\). Then \(h=O(\log H'+\log r_*)\) and
\((n+m')r_*\le n+m\). For any fixed \(a\ge1\), \((\log r_*)^a=O_a(r_*)\), giving
\((n+m')h^a=O_a((n+m)\log^a H')\).
}
\clearpage
\subsection{Parameters for one phase}\label{sec:phaseparameters}

The number of iterations is \(T=QL\). The factor \(Q\) comes from the initial mirror
potential and the accuracy we need. The factor \(L\) bounds the total sampling weight.
We give the choices in the order in which they can be computed.

\paragraph{The cut family.}
The weights \(a_e^-\) in Section~\ref{sec:coordinates} are powers of two in
\([N^{-20},N^{20}]\). Scaling them by \(N^{20}\) gives positive integers of
total weight at most \(sN^{40}\le N^{41}\). Hence the parameter \(b\) of
Theorem~\ref{thm:hierarchy} satisfies
\[
 b\le41h+17\le\widehat b,\qquad \widehat b=42h .
\]
Each of the \(5h\) runs in Lemma~\ref{lem:rows} lists at most \(\widehat b\) sets per vertex.
A row of \(M\) is obtained from two such vertex lists. In all there are at most
\(5h\widehat b s\le D\) cuts. Substituting the choices of Appendix~\ref{sec:hierarchy-proof}
in its quality bound \(96\alpha b^2\) gives \(3\cdot2^{98}b^6\).

\paragraph{The iteration bounds.}
Write \(\lceil\cdot\rceil_2\) for rounding up to a power of two.
In the last column \(a\) means that the parameter is \(O(h^a)\).
We give \(L\) and \(T\) per coordinate to exhibit the dependence on \(D\).

\medskip%
\noindent%
{\renewcommand{\arraystretch}{1.4}%
\begin{tabular*}{\linewidth}{@{\extracolsep{\fill}}lll@{}}
\toprule
Role & Choice & \(a\)\\
\midrule
Nonzeros per row & \(s_M=10h\widehat b\) & \(2\)\\
Cut quality & \(\Gamma=3\cdot 2^{98}\widehat b^6\) & \(6\)\\
Comparison radius & \(R=2\Gamma\) & \(6\)\\
Shift towards \(P_0\) & \(\sigma=2^{-22}h^{-12}\) & \(-12\)\\
Growth rate of \(1+Z'\) & \(\kappa=\lceil 2^{20}h/\sigma\rceil_2\) & \(13\)\\
\midrule
Bound on \(\Psi_0/G\) & \(H_0=1+R\lceil\log_2(1+RD)\rceil\) & \(7\)\\
Stopping threshold & \(Q=\lceil H_0/\sigma\rceil_2\) & \(19\)\\
Local estimates & \(H=\lceil2^{24}(1+h+Q+R+s_M+\kappa+\sigma^{-2})\rceil_2\) & \(24\)\\
Step limit \(t/K\) & \(K=H^4\) & \(96\)\\
Sampling weight & \(L/D=4K^2\) & \(192\)\\
Iterations & \(T/D=4QK^2\) & \(211\)\\
\bottomrule
\end{tabular*}\par}
\medskip

\noindent
The two bounds in~\eqref{eq:energy} are \(\Psi_k\le QG\) and
\(|r_e|\le r_{\max}=Ht/(2K)\), with \(t=\sqrt{G/D}\).
For the mirror coordinates we use \(S=2(Q+1+R)\) in Appendix~\ref{sec:local-bounds}.

\paragraph{Size of the constants.}
We have not optimized the constants or exponents. For example, \(h_*=7000\) suffices.
For \(h\ge7000\), we have \(R\le2^{133}h^6\le N/2\), so
\(H_0\le2^{135}h^7\) and \(Q\le2^{158}h^{19}\). Bounding the \(\sigma^{-2}\) term
in \(H\) separately gives
\[
 H\le\max\{2^{185}h^{19},\,2^{70}h^{24}\},
 \qquad K^4=H^{16}\le 2^h=N .
\]
For the last inequality use \(\log_2 7000<13\) at \(h=7000\).
Both \(h-304\log_2 h\) and \(h-384\log_2 h\) increase thereafter.

\clearpage
{\setlength{\abovedisplayskip}{7pt plus 2pt minus 4pt}%
 \setlength{\belowdisplayskip}{7pt plus 2pt minus 4pt}%
 \subsection{Bounds on the sampling weights and the steps}\label{sec:local-bounds}

\begin{lemma}\label{lem:local}
Suppose~\eqref{eq:energy} holds through the start of iteration \(k\). Then \(\sum_i\ell_i\le L\),
\(\|y-U\|_1\le HDt\), and every draw satisfies \(|b|\le|a|\le t/K\).
The hypotheses of Lemma~\ref{lem:tangent-transfer} and the mirror curvature bound in
Section~\ref{sec:points} hold.
\end{lemma}
\begin{proof}
Initially \(x=0\) is in the domain. We verify the bounds inductively.

A large mirror coordinate forces a large contribution to \(\Phi\).
If
\(|\omega_i|\ge t\), consider the last interval of length \(t\)
from zero towards \(\omega_i\). Throughout this interval \(Z_m(s)\)
has the sign of \(\omega_i\) or vanishes, and
\(1+|Z_m(s)|/t\ge\mu_i/2\). The integral from \(\omega_i^*\) to
the start of the interval is nonnegative. Hence
\[
 \int_{\omega_i^*}^{\omega_i}(Z_m(s)-U_i)\,ds
 \ge t^2(\mu_i/2-1)-t|U_i| .
\]
For \(|\omega_i|<t\) the right-hand side is nonpositive, so this
holds for all \(i\). Summing and using \(\Phi(\omega)\le QG\),
\(\|U\|_1\le RDt\) and \(Dt^2=G\) gives
\[
 \sum_i\mu_i\le SD,\qquad \|z\|_1\le SDt,\qquad S=2(Q+1+R).
\]
Let \(a_j\) be the coordinate increment in iteration \(j\). Since
each \(\ell_i\ge K^2\), the first bound in~\eqref{eq:energy} gives
\[
 \sum_{j<k}|a_j|\le\sqrt{T\sum_{j<k}a_j^2}
 \le\sqrt{8TQG}/K=\sqrt{32}\,QDt .
\]
The bound \(\|z\|_1\le SDt\) holds at every earlier step. Since
each interpolation is a convex combination, it follows that
\[
 \max\{\|x\|_1,\|y\|_1\}\le(S+6Q)Dt,\qquad \|y-U\|_1\le HDt .
\]
We need a little more care with \(\check x\), whose coordinates were
recorded at different times. Bound each \(|\check x_i|\) by all
increases in \(|x_i|\) since initialization. Interpolation increases
\(|x_i|\) by at most \(|z_i|/L\). Summing these increases and the
lengths of the coordinate steps gives
\[
 \sum_i|\check x_i|\le(TS/L+6Q)Dt=(QS+6Q)Dt\le H^2Dt.
\]

The remaining terms in~\eqref{eq:ell} depend only on the current table
of drops, since a refresh updates every weight it affects.

Fix an edge and write \(p=p_e(x)\). The penalty keeps \(p\) away
from the pole. Indeed \(\sum_e Z(p_e(x))\le f(x)-V_*\le QG<N^2\),
whereas integrating \(Z'\) over the last interval of length
\(1/\kappa\) before \(1-\sigma/2\) gives
\[
 Z(1-\sigma/2)\ge (2^{\lfloor\kappa\sigma/2\rfloor-1}-1)/\kappa>N^2
\]
by~\eqref{eq:phase-penalty}. Thus \(p<1-\sigma/2\), and
\(|p_e^0-p|\le Ht/(2K)\) implies \(p_e^0<1-\sigma/4\).

\Needspace{5\baselineskip}
To estimate \(Z'(p_e^0)\) from the penalty at \(p\), recall that
\(1+Z'\) at most doubles over any interval of length \(1/\kappa\).
This follows from \(1+E(s+1)=2(1+E(s))\) for \(s\ge0\).
Since \(|p_e^0-p|\le1/(2\kappa)\), monotonicity and integration give
\[
 Z'(p_e^0)\le 1+2Z'(p-1/(2\kappa))\le1+4\kappa Z(p).
\]
If the left side is positive then \(p_e^0>1/2\), so we can replace
the additive \(1\) by \(2|p_e^0|\). This matters when \(t\) is small,
since summing a constant over all edges could cost much more than \(Dt\).
Using \(|j(p_e^0)|\le(4/\sigma)|p_e^0|\), we obtain
\[
 |\psi'(p_e^0)|\le(4/\sigma+2)|p_e^0|+4\kappa Z(p_e(x)).
\]
The column bound gives
\(\sum_e|p_e^0|\le2\|x\|_1+\sum_e|r_e|\le3HDt\).
Since \(G=Dt^2\le Dt\) and \(Z'(p_e^0)\le|\psi'(p_e^0)|\),
\[
 \sum_e|\psi'(p_e^0)|\le H^2Dt,\qquad
 \sum_e w_e\le2\sum_e(1+|\psi'(p_e^0)|)\le4H^2D .
\]

By~\eqref{eq:phase-gradient}, \(\bar g=M^\top(\psi'(p^0)-j(q))\).
Since \(j(q_e)=q_e+J_e(P_0)\), Section~\ref{sec:coordinates} gives
\(\sum_e|j(q_e)|\le2Dt+G\le3Dt\). Each row of \(M\) has at most
\(s_M\) nonzeros, each of magnitude at most two. Thus
\(\|\bar g\|_1\le2s_M(H^2+3)Dt\le H^3Dt\), and each \(w_e\) occurs
in at most \(s_M\) cut weights. Summing~\eqref{eq:ell}, allowing
the factor of two in the choice of the weights, gives
\[
 \sum_i\ell_i\le2K^2D+8K(H^2+S+H^3+4s_MH^2)D\le L .
\]

\begingroup
\setlength{\parskip}{4pt plus 1pt minus 1pt}
\paragraph{Curvature along the step.}
Consider the interval of radius \(2Ht/K\) about a stored drop \(p_e^0\).
The interval lies below \(1-\sigma/4\) since \(p_e(x)<1-\sigma/2\)
and \(|r_e|\le Ht/(2K)\). Its length is less than \(1/\kappa\), so
\(1+Z'\) varies by at most a factor of two there. At any point \(p\)
in this interval we have \(j'(p)\le16/\sigma^2\). Using \(E'\le1+E\)
wherever defined, we obtain
\[
 w_e\le4(1+Z'(p)),\qquad
 0\le\psi''(p)\le16/\sigma^2+2\kappa w_e\le Hw_e
 \quad\text{almost everywhere}.
\]

The lower bound \(\pi_{ei}\ge |M_{ei}|/4\) gives both movement estimates
\begin{equation}\label{eq:movement}
 |\delta_e|\le t\theta_e/K,\qquad
 \mathbb E_k|M_{ei}|=\sum_i(\ell_i/L)|M_{ei}|\le4\theta_e ,
\end{equation}
where the coefficient on a null cut is zero.
Since \(\theta_e\le1\) and \(H\ge2\), we have \(|p_e(y)-p_e^0|\le |r_e|+|\delta_e|\le Ht/K\).
The curvature bound therefore limits the change of slope by
\(|\Delta_e|\le H^2tw_e/K\), with \(w_e\le4(1+Z'(p_e(y)))\).

For the sampled edge, the correction is now small compared
with its contribution to the weight. By the definition of \(C\),
\begin{equation}\label{eq:step-control}
 |C|\le4|\Delta_e|\le\frac{4H^2}{K}tw_e\le\tfrac12 tw_e .
\end{equation}
Since \(\lambda L\le1\), the definition of \(\ell_i\) in~\eqref{eq:ell} gives
\[
 |b|\le|a|\le\frac{|\bar g_i|+2|C|}{\ell_i}
          \le\frac{t}{4K}.
\]
The step bound also holds on a null edge or cut.

\Needspace{5\baselineskip}
The coordinate step changes each drop by at most \(2t/K\), since
\(|M_{ei}|\le2\) and \(|a|\le t/K\). Thus the entire step stays
within \(2Ht/K\) of the stored drops, below \(1-\sigma/4\).
Since \(F_k=2f-\mathcal A_k\), its second derivative along coordinate
\(i\) is bounded almost everywhere by
\[
 2H\sum_{e\sim i} M_{ei}^2 w_e
 \le 8H\sum_{e\sim i} w_e\le\ell_i ,
\]
by~\eqref{eq:ell}. Integrating gives the quadratic bound of
Lemma~\ref{lem:tangent-transfer}. For every incident edge
\(\ell_i\ge4Kw_e\ge160Hw_e\), so \(L_e=Hw_e\) also satisfies the lemma.

\paragraph{The mirror step.}
Since \(|b|\le t/K\),
\(1+|Z_m(s)|/t\) at most doubles over the interval traversed by
\(\omega_i\). The slope of \(Z_m\) there is at most \(2\mu_i\)
wherever defined. Integrating and using \(\ell_i\ge K\mu_i\)
and \(|b|\le|a|\), we get
\[
 \Phi(\omega')-\Phi(\omega)-\langle z-U,\omega'-\omega\rangle
 \le\mu_i b^2\le I/K\le I/8 .\qedhere
\]

\par\endgroup
\end{proof}
}
\clearpage
{\setlength{\abovedisplayskip}{7pt plus 2pt minus 4pt}%
 \setlength{\belowdisplayskip}{7pt plus 2pt minus 4pt}%
 \subsection{Finite precision in a phase}\label{sec:bits}

\noindent
We implement Section~\ref{sec:work} with \(\operatorname{poly}(h)\) bits per scalar,
preserving the saved trial guarantee before output rounding. First check input
lengths, \(\sum_v d_v=0\) and \(a_e=X_e(P_0)\in[N^{-20},N^{20}]\).
Omit loops, whose drops are zero. Assume the cuts succeed. Each remaining row of
\(M\) is nonempty by~\eqref{eq:static-coordinates}, since otherwise its endpoints
agree in every representable potential.

\paragraph{Sampling and step sizes.}
Use \(R,s_M\) from Appendix~\ref{sec:phaseparameters} and the weights of Section~\ref{sec:steps}.
Choose the least powers of two \(Q,H\) allowed there, in that order,
and take \(\lambda_k=1/\nu_k\) with \(\nu_k=L+(k\bmod L)\).
Set \(\pi_{ei}=\lceil |M_{ei}|\rceil_2/4\) and
\(w_e=\lceil1+Z'(p_e^0)\rceil_2\), with \(\lceil0\rceil_2=0\).
Since \(\sum_e\pi_{ei}\le\tfrac12\sum_e|M_{ei}|\le1\), the null edge has nonnegative probability.
For \(\ell_i\), replace \(\bar g_i\) by the stored sum \(\widetilde g_i\)
in~\eqref{eq:ell} and round the entire right-hand side up to a power of two.

\paragraph{Storing the gradient.}
Use \(f^0=r^0\) in \algref{cost}. For general \(d\), obtain a dyadic \(f^0\)
with \(Bf^0=d\) by routing each subtree's net inflow through its parent edge.
Since \(Ba-d=B(a-f^0)\), edge \(e\) contributes to~\eqref{eq:phase-gradient} the term
\[
  b_{ei}(p)=\frac{B_e^\top\mathbf 1_{S_i}}{W_i}(a_e-f_e^0)
       +M_{ei}\bigl(j(p)+Z'(p)\bigr).
\]
At a refresh store \(p_e^0=p_e(x)\) exactly. Round \(b_{ei}(p_e^0)\) to the nearest multiple
\(b^0_{ei}\) of \(\zeta=N^{-2000}\), breaking ties consistently. Subtract the old rounded
entry and add the new one exactly. Thus the stored sum
\(\widetilde g_i=\sum_e b_{ei}^0\) satisfies
\(|\widetilde g_i-\bar g_i|\le D\zeta\) regardless of the number
of refreshes.

\paragraph{Effect on convergence.}
Condition on the current state. Storing drops exactly leaves
\(F_k\) and~\eqref{eq:reset} unchanged. It also lets us compute \(C\) exactly
from the two rational slopes. Write \(g^F=\nabla F_k(y)\) and let \(\widehat g_i\)
be the exact estimate~\eqref{eq:estimate} at this state. On a real cut take
\[
 b=\operatorname{round}_{\zeta}\!\left(
 -\frac{L(\widetilde g_i+2C)}{\nu_k\ell_i}\right),
 \qquad a=\frac{\nu_k b}{L},
\]
rounding to the nearest grid point. Thus \(b=\lambda La\) exactly.
Take \(C=0\) on a null edge and \(a=b=0\) on a null cut.

Since \(\nu_k<2L\), rounding \(b\) changes \(a\) by at most \(\zeta\).
For the effective derivative \(\gamma_i=-\ell_i a\), this gives
\[
 |\gamma_i-\widehat g_i|
 \le (D+L)\zeta\le\rho,\qquad \rho=N^{-1000},
\]
provided the weights sum to at most \(L\). For sampling, every incidence
has \(a_e\ge N^{-20}\) and \(W_i\le DN^{20}\), so
\(\pi_{ei}\ge |M_{ei}|/4\ge N^{-44}\).

Assume both stopping bounds hold through the start of the step.
Repeat the induction of Appendix~\ref{sec:local-bounds} up to the sum of the cut weights.
The norm and curvature estimates are unchanged. Rounding adds at most \(D^2\zeta\) to
the bound on the stored gradient's \(\ell_1\)-norm, giving
\[
 \|\widetilde g\|_1\le 2s_M(H^2+3)Dt+D^2\zeta\le H^3Dt .
\]
Thus \(\sum_e\theta_e\le\sum_i\ell_i/L\le1\), and~\eqref{eq:movement} holds with the
actual probabilities. Applying~\eqref{eq:step-control} to the exact \(C\) gives
\[
 \frac{|\widehat g_i|}{\ell_i}
 \le\frac{|\widetilde g_i|+2|C|+D\zeta}{\ell_i}
 \le\frac{t}{4K}+D\zeta,\qquad
 |b|\le |a|\le\frac{t}{4K}+D\zeta+\rho\le\frac{t}{K}.
\]
Here \(t\ge N^{-56}\) and \(K^4\le N\). This suffices for the
remainder of the induction, including the curvature bound along the
actual step.

We check the two moments used in~\eqref{eq:descent}. Fix the state and cut.
The conditional mean of \(\widehat g_i\) is still \(g_i^F\), and
\(|g_i^F|,|\widehat g_i|,|\gamma_i|\le\ell_i\) by the step bounds.
Since \(|\gamma_i^2-\widehat g_i^2|\le 2\ell_i\rho\), the actual step satisfies
\[
 g_i^F\mathbb E a\le-\frac{(g_i^F)^2}{\ell_i}+\rho,\qquad
 \mathbb E I\le \frac{(g_i^F)^2+4\operatorname{Var}(C)}{\ell_i}+2\rho .
\]
Adding yields \(g_i^F\mathbb E a+\mathbb E I\le
4\operatorname{Var}(C)/\ell_i+3\rho\).
The refresh inequality~\eqref{eq:transfer} holds for any feasible step,
so~\eqref{eq:variance} incurs an additive \(3\rho\).

For the mirror step, \(b=\lambda La\) gives
\(\|\mathbb E_k[\omega'-\omega]+\lambda g^F\|_\infty\le\lambda\rho\).
The quadratic estimate still holds since \(|b|\le|a|\le t/K\).
The total additional error in~\eqref{eq:combined} is therefore at most
\[
 3\rho+\lambda\rho\|z-U\|_1
 \le 3\rho+\lambda\rho(S+R)Dt\le\frac{\sigma G}{2L},
\]
where \(S=2(Q+1+R)\), \(G\ge N^{-110}\) and \(L\le N^2\).
Thus~\eqref{eq:noise-step} has slack
\(\sigma G/(2L)\). The drop bound follows as before from~\eqref{eq:movement}
and \(|a|\le t/K\), so the stopping and output probabilities are unchanged.

For the variance bound~\eqref{eq:noise-stop}, we have
\[
 L\mathbb E_k I_k=\sum_i\mathbb E_k[\gamma_i^2\mid i]
 \ge\sum_i\mathbb E_k[\widehat g_i^2\mid i]-2L\rho
\]
since \(\sum_i\ell_i\le L\). Thus the bound holds for both estimates.
Using \(\widehat g_i\) costs at most \(\rho/4\) per included step in expectation
in the term \(I_k/8\), within the slack above.

\paragraph{Exact grids.}
Both \(b\) and \(t\) lie on the \(\zeta\) grid, so \(\omega\) does too.
For \(j=\lfloor|\omega_i|/t\rfloor\), the mirror formula
\(
  |z_i|=2^j|\omega_i|+\bigl(2^j(1-j)-1\bigr)t
\)
keeps \(z\) on this grid. Here \(j=O(h)\), since \(2^j\le\mu_i\le SD\)
before an included step and \(|b|\le t/K\) increases \(j\) by at most one.
For \(\beta=\lfloor k/L\rfloor\), the scale of Section~\ref{sec:work} is \(A_k=2^\beta\nu_k\),
with \(A_{k+1}=2^\beta(\nu_k+1)\) even at the end of a block.
Thus \(A_{k+1}x'=A_kx+2^\beta z+A_{k+1}a\mathbf e_i\) keeps \(A_kx\) and \(\xi_i=A_k(x_i-z_i)\)
on the \(\zeta/L\) grid. Their numerators need \(O(Q+h)\) bits since \(A_T=2^QL\)
and the iterates have polynomial magnitude in \(N\).

\paragraph{Operand sizes.}
Let \(B_{\rm in}\) bound the input bit lengths. Subtree sums need \(O(h)\) extra bits.
At step \(k'\) we recompute \(\ell_i\) using \(\check x_i=z_{k',i}+\xi_{k',i}/A_{k'}\)
on the \(\zeta/(LA_{k'})\) grid. We round the resulting weight in~\eqref{eq:ell}.
Each drop is computed afresh from at most \(s_M\) fractions. Each slope thus uses
\(O((1+s_M)(B_{\rm in}+Q+h))\) bits since the exponent in \(Z'(p)\) is at most
\(\kappa\sigma=O(h)\) for \(p<1\). If step \(k_0\) last refreshed \(e\), the two slopes in \(C\)
use scales \(A_{k+1}\) and \(A_{k_0+1}\). Multiplying their denominators preserves the bit bound.
Neither \(\Psi_k\) nor \(\mathcal W_e\) is computed.

\paragraph{Rounding the output.}
Compute \(P(y)_v\) from \(P_0(v)\) and the lists at \(v,r\) (Lemma~\ref{lem:rows}).
Since \(W_i\ge N^{-21}\),
\(\|P(y)-P_0\|_\infty\le N^{21}\|y\|_1\le N^{21}HDt\).
Check the bound \(N^{21}HDt\), then round each \(P(y)_v\) to the nearest multiple of \(\zeta\).
This keeps \(P(r)=0\) and uses \(O(B_{\rm in}+h)\) bits per entry.
Each entry moves by at most \(\zeta/2\), so each drop changes by at most
\(a_e\zeta\le N^{20}\zeta\) and stays below \(1-\sigma/8\).
On this interval the absolute derivative in \(p\) of~\eqref{eq:link-error} is at most
\[
  |j(p)|+|j(q_e)|+|p-q_e|(8/\sigma)^2\le N^{32}.
\]
Here \(1/(1-q_e),|q_e|\le D+2\) and \(|p|\le3HD\). Thus \(J\) changes by at most \(DN^{52}\zeta<G/8\).

\smallskip\noindent\textbf{Checks.}\enspace
After cut construction cap all operands and intermediates at a sufficiently large multiple of
\((1+s_M+h^2)(B_{\rm in}+Q+h)\) bits. Check exponents before forming powers and unused mass
before each draw. Abort on a failed check, a missing row, a nonpositive denominator or a limit
violation. All included steps pass after a successful construction.

}

\clearpage
\section{Bit complexity of the static cut construction}\label{sec:hierarchy-proof}

\begin{theorem}[Static congestion approximator]\label{thm:hierarchy}
Let a connected undirected graph \(G\) of size \(s=|V|+|E|\) have positive integral edge
capacities of sum \(W\). Set \(b=\lceil\log_2(2^{16}(s+W))\rceil\).
In \(s\,b^{O(1)}\) bit operations we can construct a laminar family containing the
singletons, with at most \(b\) sets per vertex. With probability at least \(3/4\) it
is a congestion approximator of quality \(O(b^6)\).
\end{theorem}

Write \(\delta_G(C)\) for the capacity of the cut \(C\). Quality \(q\) means that
every balanced demand \(z\) passing the tests \(|z(C)|\le\delta_G(C)\) for all
\(C\) in the family can be routed with congestion at most \(q\).

Notation in this appendix is local. The weights in Lemma~\ref{lem:rows} range from
\(N^{-21}\) to \(N^{21}\), and \(N\) need not be polynomial in \(s\). We retain the
partial partitions of Fleischmann, Li and Li~\cite{FLL} (FLL), using dyadic flows and
rational comparisons. Only the projections for splitting blocks are random. With
probability at least \(3/4\) they satisfy all required bounds simultaneously.
Set \(\rho=2^{-16}\), \(T=2^{44}b^2\), \(k=8T\) and \(\alpha=4Tk\).

\paragraph{Building the family.}
Start with singletons. Form disjoint new blocks and restrict the old
partition to the remaining vertices. Let \(d(v),d'(v)\) be the old and new capacities
from \(v\) to other blocks. We halve \(d(V)\) each time. Since initially \(d(V)\le2W\),
integrality and connectivity give one block within \(b\) levels. We require two properties.
\begin{itemize}
\item Within each new block there is a path routing of congestion two in which
each \(v\) sends \(d'(v)\) and receives at most \(d(v)/4\).
\item Balanced demands bounded by \(d+d'\), one per new block, can be routed simultaneously
in \(G\) at congestion \(\alpha\). Here \(d+d'\) bounds the degree in the union of the two boundaries.
\end{itemize}

Take as tests \(C\) the blocks of the common refinement of each suffix of the partitions so far.
Shortening the suffix coarsens the refinement, so the tests are laminar. Each \(C\) lies
in a current block, so \(d(C)\le\delta_G(C)\). For \(\ell\le b\) levels and boundary
routing congestion \(\beta=2\), FLL Lemma~6.2 routes every balanced demand passing the tests
up to a residual bounded by \(d\), with congestion \(48\alpha\beta\ell^2\le96\alpha b^2=:q\).
At termination \(d=0\).

\paragraph{A rational flow test.}
Write \(\operatorname{div} f\) for net outflow. Given a balanced target \(z\) in a directed
network and a list \(\mathcal C\) of tests, let \(B_C>0\) bound both \(|z(C)|\) and
\(|(\operatorname{div}f)(C)|\) for any capacitated response \(f\). Start with
\(w_{C,\pm}=1\). Send full capacity down strict
decreases of \(\pi_v=\sum_{C\ni v}(w_{C,+}-w_{C,-})/B_C\), zero elsewhere.
Sweep the upper level sets of \(\pi\), grouping ties, and return any whose
demand exceeds its outgoing capacity. Otherwise summing against price gaps gives
\(\pi^\top(z-\operatorname{div} f)\le0\). For \(0<\epsilon\le1/4\) update
\[
 g_{C,\pm}=\pm(z-\operatorname{div} f)(C)/B_C,\qquad
 w_{C,\pm}\gets w_{C,\pm}(1+\epsilon g_{C,\pm}/8).
\]
Total weight never increases. Since \(|g_{C,\pm}|\le2\) and
\(\ln(1+x)\ge x-x^2\) for \(|x|\le1/2\), each mean \(g_{C,\pm}\) after \(J\) rounds
is at most \(8\ln(2|\mathcal C|)/(\epsilon J)+\epsilon/2\).
Taking \(J\) a sufficiently large power of two of order \(b/\epsilon^2\) gives
an average flow with residual at most \(\epsilon B_C\) on each test.

\paragraph{Routing the residual exactly.}
Each auxiliary graph \(H\) below has size \(O(s)\), dyadic capacities of \(O(b)\)
bits and a root \(o\). Its laminar tests avoid \(o\), include every other singleton
and have depth \(O(b)\) and quality \(Q\ge2\), a power of two polynomial in \(b\).
For a balanced demand passing at scale \(\lambda\), that is,
\(|z(C)|\le\lambda\delta_H(C)\), give each direction \(Q\lambda\) times its capacity and take
\(B_C=Q\lambda\delta_H(C)\), \(\epsilon=1/(2Q)\). No cut can fail. The residual
passes at scale \(\lambda/2\). Repeat on this residual for \(O(b)\) halvings, then finish on a tree.
Indeed, capacities lie in \([2^{-O(b)},2^{O(b)}]\), so the sum of the nonroot
singleton bounds falls below \(\lambda\) times the minimum capacity.
The total congestion is at most \(2Q\lambda+\lambda\le3Q\lambda\).

\clearpage
\paragraph{One-sided cuts.}
We adapt FLL Appendix~A to match vertices and route the new boundary.

\begin{lemma}[One-sided cut]\label{lem:one-sided}
In an auxiliary graph \(H\) as above, given \(U_0\ni o\), we can find
\(o\in U\subseteq U_0\) with \(\delta_H(U)\le2\delta_H(U_0)\) and a flow of
congestion at most two sending at least the capacity of each boundary edge
into \(U\), with zero divergence on \(U\setminus\{o\}\).
\end{lemma}

\begin{proof}
Start with \(U=U_0\) and zero flow. Write \(c_f(X,Y)\) for the residual capacity
from \(X\) to \(Y\) and \(r(X)=c_f(\overline X,X)\), with complements in \(H\).
Each directed residual capacity is at most twice the undirected edge capacity.
We reduce \(r(U)\) by sending flow into \(U\) or shrinking \(U\).

An arc entering \(U\cap C\) from outside \(U\) need not cross \(C\). For instance,
a subdivision vertex in \(C\) may lie outside \(U_0\) even when both its neighbors
belong to \(U_0\cap C\). We therefore trim the current set before \emph{every}
flow test, including the first and the one after any change of cut.

Set \(B=U\). Process the tests \(C\) in decreasing order of size, deleting
\(B\cap C\) from \(B\) whenever
\[
 c_f(\overline B,B\cap C)>2\delta_H(C).
\]
A deletion decreases \(r(B)\), since every newly exposed arc crosses \(C\).
Immediately after processing \(C\), we have \(r(B\cap C)\le4\delta_H(C)\).
At most \(2\delta_H(C)\) enters from outside \(B\), and at most that much
enters from \(B\setminus C\). By laminarity a later test \(D\) is disjoint from
\(C\) or strictly contained in it. A disjoint deletion leaves \(B\cap C\) unchanged.
In the other case put \(X=B\cap C\) and \(Y=B\cap D\) just before deleting \(Y\).
The newly exposed arcs cross \(D\), so
\[
 r(X\setminus Y)-r(X)
 =c_f(Y,X\setminus Y)-c_f(\overline X,Y)
 \le 2\delta_H(D)-c_f(\overline B,Y)<0 .
\]
Thus the bound holds for every test at the end of the pass.

Stop with \(U=B\) if \(r(B)<c_{\min}/16\), where \(c_{\min}\) is the minimum capacity.
Otherwise retain the residual arcs internal to \(B\) and replace each entering
arc by an arc of equal capacity from a new source to the same head.
Target \(r(B)/2\) from the source to \(o\). For \(B\cap C\) the incoming capacity
is still at most \(4\delta_H(C)\), and outgoing arcs cross \(C\), contributing at
most \(2\delta_H(C)\). Neither terminal belongs to \(B\cap C\).
Use \(B_C=8\delta_H(C)\), retaining the original labels even for coincident
intersections. Use \(r(B)\) for the source singleton.

If the test returns a violating source side \(S\), set \(U=B\setminus S\).
Then \(r(U)\) equals the outgoing capacity of \(S\), below \(r(B)/2\).
Otherwise map the source arcs back to the original entering arcs, add the
flow update and set \(U=B\). The injection \(I\ge(1/2-\epsilon)r(B)\)
reduces \(r(U)\) by exactly \(I\), so total injection is at most \(\delta_H(U_0)\).
Since \(16r(U_0)/c_{\min}\le 2^{O(b)}\) and each step multiplies \(r(U)\) by at most
\(1/2+\epsilon\le3/4\), we can fix a bound of \(O(b)\) steps in advance.

After stopping, correct each update using its own set \(B\). Negate the update's
divergence on \(B\setminus\{o\}\), put zero outside \(B\) and balance at \(o\). Every test
avoids \(o\), so the correction demand on \(C\) is bounded by
\(8\epsilon\delta_H(C)\). Route it at congestion \(24Q\epsilon\). Use the step bound to choose dyadic
\(\epsilon=\Theta(1/(bQ))\) in advance for total correction congestion
at most \(1/16\). Each corrected update delivers \(I\) to \(o\) and
has zero divergence on the final \(U\setminus\{o\}\). Each boundary edge still
sends at least \(7/8\) of its capacity inward, so
\(\tfrac78\delta_H(U)\le\sum I\le\delta_H(U_0)\).
Scaling the flow by \(3/2\) proves the lemma.
\end{proof}

\paragraph{Bit complexity.}
Restart the weights on each call. Prices serve only for comparisons. Each price is a sum
of \(O(b)\) products of \(O(J)\) rational factors, where \(J=b^{O(1)}\). Each response uses zero or full dyadic
capacity, so averaging adds only \(\log_2 J\) binary places. Thus over \(O(b)\) updates and halvings
the factors and prices use \(b^{O(1)}\) bits. Rebuild each \(H\) from the original capacities
and rounded degrees. Trimming scans the test lists, updating entering capacities
as vertices leave, once per edge end. All passes cost \(s\,b^{O(1)}\) bit operations.

\clearpage
\paragraph{Auxiliary graphs.}
At the start of a transition \(d(V)>0\). Round each positive \(d(v)\) up to a
power of two \(a_v\), leaving zeros unchanged. Use \(a\) as mass, with
\(M=a(V)\le2d(V)\le4W\). Start with a single candidate \(V\).
In \(H\), multiply capacities inside candidates by \(k\) or one. Join each positive \(v\)
to the root \(o\) by a private edge of capacity in \([\rho a_v,a_v]\). Subdivide all
edges between candidates and selected root edges once, preserving capacity on both halves.

Assign every subdivision vertex to an adjacent original vertex. Extend \(C\) to
\(\widehat C\) by including vertices assigned to members of \(C\).
Add all nonroot singletons and remove duplicates. The tests remain laminar of depth at most \(b+1\).
For a balanced demand passing them, move each subdivision vertex's demand to
its owner at congestion two by its singleton bound. The resulting demand \(z\)
on \(V\) satisfies
\[
 |z(C)|\le\delta_H(\widehat C)\le k\delta_G(C)+a(C)\le(k+2)\delta_G(C).
\]
Indeed a subdivided edge of \(G\) contributes only if its endpoints straddle
\(C\), and \(a(C)\le2d(C)\le2\delta_G(C)\).
Summing over current blocks gives \(|z(V)|\le(k+2)d(V)\).
Thus \(z-z(V)d/d(V)\) passes at scale \(2(k+2)\). Apply FLL Lemma~6.2 and
lift its flow to \(H\). Restoring the subtracted term leaves at most
\(3(k+2)d\) in absolute value to send along the root paths. Thus the congestion
is at most \(2+2(k+2)q+3(k+2)/\rho\le Q=2^{\lceil\log_2(16kq/\rho)\rceil}\).

\paragraph{Matching inside a cut.}
In each of \(T\) rounds split the positive vertices of each candidate into
\(L,R\) with \(a(L)\le a(R)\), as specified below. Use multiplier \(k\),
direct root edges of capacity \(a_v\) on \(R\) and two-edge paths of capacity
\(\rho a_v\) on \(L\). Apply Lemma~\ref{lem:one-sided} to \(U_0=V\cup\{o\}\).
Split each candidate into its children inside and outside \(U\).

All subdivision vertices lie outside \(U\). Thus every edge leaving an inside
child carries flow inwards except possibly direct root edges on \(R\).
Treat all inflows as supplies. Conservation gives paths within the child to root
exits on \(R\), plus cycles. Use dynamic trees~\cite{ST} to subtract path or cycle
minima. Each subtraction exhausts an edge, supply or exit, giving \(O(s)\)
endpoint pairs. Each \(v\in L\cap U\) receives at least \(\rho a_v\) via its root path.
Keep exactly that much from \(v\), truncating at most one path on the same dyadic grid.
Discard all other paths and halve the retained amounts. The matches have degree
\(\rho a_v/2\) on \(L\cap U\), degree at most \(a_v\) on \(R\) and congestion at most \(k\) in \(G\).

\paragraph{Which branches survive.}
Let \(E\) be the original capacity between candidates. Both halves of each subdivided edge
cross \(U_0\), so \(\delta_H(U_0)=2E+2\rho a(L)\le2E+\rho M\). While \(E\le\rho M/2\),
\(\delta_H(U)\le2\delta_H(U_0)\le4\rho M\). Newly separated edges have multiplier
\(k\), so \(E\) grows by at most \(4\rho M/k\) per round. Since \(k=8T\) and
\(E\) starts at zero, the bound persists.

An outside child retaining over \(3/4\) of its parent's mass has over a third of
its own mass on \(R\). Those direct root edges cross the cut, so all such
children together weigh at most \(12\rho M\) per round. Discard final candidates
whose branch took such a child more than \(T/2\) times. Summing these charges
over rounds bounds the discarded mass by \(24\rho M\). Every surviving branch
of positive mass takes at most \(4b\) other outside steps since each reduces mass
by at least a quarter and the final mass is at least one. Thus it takes at
least \(T/3\) inside steps.

\paragraph{Exchanges.}
Start \(P_v=\mathbf e_v\) on vertices of positive mass. For each round with
matches \(m_{uv}=m_{vu}\) form the averaging matrix \(D\) on these vertices by
\[
 D_{uv}=\frac{m_{uv}}{2a_u}\quad(u\ne v),\qquad
 D_{uu}=1-\sum_{v\ne u}D_{uv}\ge\tfrac12,\qquad P\gets DP .
\]
Since \(a_uD_{uv}=a_vD_{vu}\), we have \(a^\top D=a^\top\).
Each exchange stays within one inside child.

\clearpage
\paragraph{Choosing the two sides.}
Zero-mass parents have \(L=R=\varnothing\). In each positive parent let
\(\mu\) be the weighted mean of the old rows and
\(\Psi=\sum_v a_v\|P_v-\mu\|_2^2\). Before each round project the rows
onto \(512b\) fresh independent uniform sign vectors. In each parent take
the projection with greatest weighted sum of squared deviations.
With probability at least \(3/4\) throughout, this maximum is at least \(\Psi/2\)
and every squared projection of a centered row or pair difference is at most
\(256b\) times its squared norm.%
\footnote{Condition on the past. By the sign fourth moment and Cauchy--Schwarz,
the projected sum has mean \(\Psi\) and second moment at most \(3\Psi^2\).
Paley--Zygmund gives success probability at least \(1/12\) per draw.
Apply a union bound to the failure probability \((11/12)^{512b}\) per parent
and the sign tail \(2e^{-128b}\) per vector and draw over all \(bT\) rounds.}
Center at a weighted median and orient the result \(x\) so \(L=\{x>0\}\)
carries at least half the weighted sum of squares. Thus \(a(L)\le a(R)\)
for \(R=\{x\le0\}\) and \(F=\sum_La_v x_v^2\ge\tfrac12\sum_v a_v x_v^2\ge\Psi/4\),
since centering at the mean minimizes the full sum.

\paragraph{Variance decrease.}
A child's variance is bounded by its sum of squared deviations from the old mean.
Restrict sums to the parent. In the variance identity for row \(u\), pairing the
holding weight with \(D_{uv}\) contributes
\(a_uD_{uu}D_{uv}\|P_u-P_v\|_2^2\) to the decrease.
Counting both ends of each unordered match, the inside child therefore loses at least
\[
 \sum_{v\notin U}a_v\|P_v-\mu\|_2^2+\tfrac12\sum_{uv}m_{uv}\|P_u-P_v\|_2^2
 \ \ge\ \frac{\rho}{1024b}
 \Bigl(\sum_{L\cap U}a_vx_v^2+\sum_{L\setminus U}a_v(x_v-\bar x)^2\Bigr).
\]
Here \(\bar x\) is the weighted mean of \(x\) in the parent. The inequality uses the projection bounds,
\(x_u-x_v\ge x_u\) on matches from \(L\), and the matched degree \(\rho a_u/2\).
By Cauchy--Schwarz, \(\bar x_+\sqrt{a(L)}\le\sqrt F/2\) since \(L\) has at most
half the mass. Subtracting \(\bar x\) on part of \(L\) thus reduces the weighted
norm by at most \(\sqrt F/2\), so the parentheses give at least \(F/4\).
Variance never increases and each inside step removes
at least \(\rho\Psi/(2^{14}b)\). On every surviving positive branch,
\(\Psi\le4W\exp(-\rho T/(2^{16}b))\), so rows agree within
\(2\sqrt{|V|\Psi}\le1/(4W)\) in \(\ell_1\).

\paragraph{Mixing on survivors.}
Route balanced \(d\)-bounded demands \(z\), one per survivor, backwards through the exchanges
as in FLL Lemma~5.6. Send fraction \(D_{uv}\) of each load at \(u\) to \(v\). By stationarity,
total absolute loads stay bounded by \(a\), so each pair carries at most \(m_{uv}\) in total.
Subtract a common row to get \(\|\sum_v z_vP_v\|_1\le\|z\|_1/(4W)\).
Since \(\sum_z\|z\|_1\le d(V)\le2W\), a spanning tree carries all residuals at congestion
one, for a total of \(Tk+1\).

\paragraph{The final cut.}
Use multiplier one and direct root edges \(a_v/64\). Omit discarded candidates
from \(U_0=V\cup\{o\}\). Lemma~\ref{lem:one-sided} gives
\(\delta_H(U)\le2(2E+24\rho M/64)\le3\rho M\).
Keep nonempty inside children as new blocks. A zero-mass block would be proper and so have
inflow but no root exit, contradicting conservation. Each crossing incident to a new
block meets the cut directly or via a subdivision outside \(U\). The rest are old crossings
among excluded vertices of total \(d\)-mass at most \(64\delta_H(U)\) by their root edges.
Thus \(d'(V)/2\le65\delta_H(U)\le d(V)/4\).

As in the matching step, treat all inflows, even from \(o\), as supplies.
Decompose into paths and cycles. Keep paths of total weight \(d'(v)\) from each \(v\)
within its block to root exits. Congestion is at most two and each exit receives at most \(a_v/32\le d(v)/16\le d(v)/4\).
Split each block's balanced demand bounded by \(d+d'\) as \(z_0+z_1\) with \(|z_0|\le d\) and \(|z_1|\le d'\).
Move \(z_1(v)\) by scaling the paths from \(v\) by \(z_1(v)/d'(v)\) when \(d'(v)>0\).
The remaining demands are balanced and bounded by \(5d/4\) in each block.
Extend by zero to the survivors for total congestion \(2+\tfrac54(Tk+1)\le\alpha\).

Replay sparse exchanges on signs (FLL Lemma~5.2). Dividing by \(2a_u\) adds \(O(b)\) binary
places per round beyond match precision. Scale variances by parent mass for comparisons.
The \(b^{O(1)}\) passes cost \(s\,b^{O(1)}\) bit operations. Return singletons on failed exact routing or overrun.

\end{document}